%% file: main.tex
\documentclass[sigconf]{acmart}
\usepackage{graphicx} % Required for inserting images
\usepackage{array} 
\usepackage{menukeys}
\usepackage{subcaption}
\usepackage{listings}
\usepackage{multirow}
\usepackage{makecell}
\usepackage{array}
\usepackage{placeins}
\usepackage{threeparttable}
\newcolumntype{L}[1]{>{\raggedright\arraybackslash}p{#1}}
\newcolumntype{C}[1]{>{\centering\arraybackslash}p{#1}}
\definecolor{promptbg}{gray}{0.95}
\definecolor{promptframe}{gray}{0.5}
\lstdefinestyle{prompt}{
  basicstyle=\ttfamily\footnotesize,
  breaklines=true,
  breakindent=0pt,
  columns=fullflexible,
  frame=single,
  rulecolor=\color{promptframe},
  backgroundcolor=\color{promptbg},
  showstringspaces=false,
  upquote=true,
  aboveskip=6pt,
  belowskip=6pt,
  xleftmargin=4pt,
  xrightmargin=4pt,
  framexleftmargin=4pt,
  framexrightmargin=4pt,
  tabsize=2,
  keepspaces=true,
  escapeinside={(*@}{@*)},
  literate={±}{{$\pm$}}1 {—}{{---}}1 {–}{{--}}1 {’}{{'}}1
}

\title{RateAD: Supporting Audio Description Quality Control through Structured Review}

\begin{abstract}

Audio description (AD) makes video accessible to blind and low-vision audiences, but AD produced outside professional settings lacks quality control (QC) to locate and characterize issues. We introduce RateAD, a review instrument that lets reviewers flag problems at timestamps, assign categories informed by guidelines and expert consultation, and collect comprehension and enjoyment ratings. We tested RateAD on ten videos with AD from four approaches: two AI methods, AI descriptions revised by one human, and descriptions written by trained describers. We included 23 human raters (blind audience reviewers, blind QC specialists, and sighted accessibility experts) and ten vision--language models (VLMs). Human raters showed consistent flag-count rankings, and higher counts corresponded to lower comprehension and enjoyment. Several VLMs aligned with human consensus rankings; their evaluations identified issues humans missed but also raised incorrect concerns. These results show how RateAD can support structured human and VLM review while keeping judgments open to inspection.
\end{abstract}

\author{Lana Do}
\authornote{Corresponding author.}
\affiliation{%
  \institution{Northeastern University}
  \country{United States}
}
\email{do.ng@northeastern.edu}

\author{Shasta Ihorn}
\affiliation{%
  \institution{San Francisco State University}
  \country{United States}
}
\email{sihorn@sfsu.edu}

\author{Charity M. Pitcher-Cooper}
\affiliation{%
  \institution{The Smith-Kettlewell Eye Research Institute}
  \country{United States}
}
\email{cpc@ski.org}

\author{Gio Jung}
\affiliation{%
  \institution{San Francisco State University}
  \country{United States}
}
\email{gjung1@sfsu.edu}

\author{Andrew Scott}
\affiliation{%
  \institution{San Francisco State University}
  \country{United States}
}
\email{ats@sfsu.edu}

\author{Hao (Alan) Wang}
\affiliation{%
  \institution{Northeastern University}
  \country{United States}
}
\email{hao.wangh5@northeastern.edu}

\author{Alexander Mario Blum}
\affiliation{%
  \institution{Enrich Your Academics}
  \country{United States}
}
\email{alexander.m.blum@gmail.com}

\author{Mina Park}
\affiliation{%
  \institution{Northeastern University}
  \country{United States}
}
\email{mi.park@northeastern.edu}

\author{Vassilis Athitsos}
\affiliation{%
  \institution{University of Texas at Arlington}
  \country{United States}
}
\email{athitsos@uta.edu}

\author{Ilmi Yoon}
\affiliation{%
  \institution{Northeastern University}
  \country{United States}
}
\email{yoon.i@northeastern.edu}

\begin{document}

\maketitle

\section{Introduction}

Audio description (AD) provides video accessibility for blind and low vision (BLV) audiences. Effective AD depends on what is described, when it is delivered, and how it fits the surrounding dialogue, sounds, and narrative~\cite{Snyder2014,2024DescribedDCMP}. In professional production, quality control (QC) connects these considerations to specific problems in a script or specific track. Reviewers identify \textit{where} problems occur and \textit{what} needs attention, providing feedback that guides revision~\cite{bennett2025workpractices}. 

As user-generated content has grown to an unprecedented scale~\cite{borghol2011characterizing,nguyen2024why}, many videos do not receive professional AD because of constraints such as time, cost, or production priority~\cite{natalie2021efficacy,li2025videoa11y}. To help meet viewer access needs, including requests for specific videos from individual viewers~\cite{pitchercooper2023youdataset}, AD has increasingly been provided through volunteer contributions~\cite{YouDescribeYouDescribe.Https://www.youdescribe.org/}, semi-automated authoring~\cite{yuksel2020humanintheloop}, and fully automated generation~\cite{wang2021toward}. These approaches, however, may not include the dedicated QC processes found in professional AD workflows~\cite{bennett2025workpractices,matamala2021audiodescription}. Prior research has evaluated AD produced in these settings through reference-based metrics, structured quality ratings, and audience-reception measures such as comprehension and enjoyment~\cite{ye2024mmad,natalie2021efficacy,li2025videoa11y}. These approaches support benchmarking and assessment of the viewing experience, but scores alone do not necessarily identify which passages need attention or what should change. This leaves a need for a systematic review method that extends the problem-identification practices of professional QC to these production settings.

We introduce \textbf{RateAD}, a structured review instrument for flagging AD problems during viewing. Its issue categories draw on professional AD guidance and consultation with a blind research scientist, a trained audio describer, and a blind QC specialist. An accessible web interface lets reviewers flag a problem at a specific time, select one or more categories, and optionally add a note. Reviewers also rate overall comprehension and enjoyment. Our goal is to make systematic AD quality review available beyond dedicated professional workflows, while preserving the connection between an assessment and the particular problems behind it.

The growing scale of automated AD production raises a further question: can QC scale with it? Specifically, can vision--language models (VLMs) use this instrument to support that process? Prior work found that VLMs could approximate expert quality ratings while providing substantially less actionable justifications~\cite{do2026scalable}. Rather than asking models only to assign scores, we adapt RateAD's categories and timestamped reporting format for VLM review. This allows us to examine not only their assessments of relative quality, but also where they identify problems and how they characterize them.

Our evaluation of RateAD used ten videos spanning multiple genres, with AD from four production sources: minimal-prompt AI generation, guideline-informed AI generation with video context, guideline-informed AI generation with video context and human revision, and trained-describer-authored AD. We conducted two studies. The human study involved 23 raters across three groups—blind audience members, blind QC specialists, and sighted accessibility experts—while the VLM study applied the same structured review task to ten VLMs. We address two research questions:
\begin{enumerate}
    \item[\textbf{RQ1:}] Does a problem-focused rating structure support consistent judgments of AD quality across human rater groups?
    \item[\textbf{RQ2:}] How closely do VLM raters using the same structure align with human reviewers in their AD quality judgments and the specific problems they flag?
\end{enumerate}

Human raters were consistent in how they ranked videos by flag count, and videos with more flags generally received lower comprehension and enjoyment ratings. Categories and notes captured both shared concerns and differences among rater groups. Several VLMs produced quality rankings closely aligned with human consensus despite flagging more issues overall. Agreement on specific problems was partial: VLMs and humans often flagged the same problems, but each also flagged issues the other did not, and they did not always agree on the type of problem at the same point in a video. Inspection of individual flags showed that VLMs sometimes caught specific errors that human raters missed, but also produced nuisance flags on low-consequence details or misjudged otherwise appropriate AD. These findings suggest that VLMs can provide an initial assessment and candidate concerns, while human reviewers examine what warrants revision.

This paper contributes:
\begin{enumerate}
    \item \textbf{RateAD}, a structured review instrument and accessible interface that translate professional AD quality considerations into timestamped issues and optional explanations.
    \item \textbf{An empirical study with three human rater groups}, examining how they assess AD through RateAD, the consistency and quality differentiation of their judgments, and similarities and differences in their reported concerns.
    \item \textbf{A study of VLMs as RateAD reviewers}, comparing their assessments with human review and demonstrating how individual flags make model judgments inspectable beyond aggregate ranking agreement.
\end{enumerate}

\section {Related Work}
\subsection{AD Principles and Professional Quality Control}
\label{sec:ad-quality-context}

Audio description (AD) is experienced alongside dialogue, music, sound effects, and preceding descriptions as a video plays. Professional guidance treats quality as a matter of both the information conveyed and its relationship to the surrounding program: descriptions should communicate important visual information, remain accurate and concise, avoid unnecessary repetition of the soundtrack, and fit the timing, style, and intended audience of the content~\cite{Snyder2014,2024DescribedDCMP,NationalCenterforAccessibleMedia2017AccessibleGuidelines,iso20071_21}. These resources establish a foundation for accessible description, but primarily guide authoring and conformance rather than specify a shared procedure for recording and comparing quality judgments.

Professional quality control (QC) provides a practical model for applying these principles. AD production involves specialized work across writing, narration, mixing, and review, with QC specialists examining descriptions for problems that can be addressed before delivery~\cite{bennett2025workpractices}. Blind and low-vision (BLV) QC professionals contribute to this review by assessing clarity, relevance, language, timing, and integration with the program~\cite{Snyder2014,fryer2016introduction,ofcom2023quality,bennett2025workpractices}. Streaming platforms such as Amazon and Netflix, which are required to provide AD under accessibility standards~\cite{WCAG21,ituT70121}, publish style guides that also specify technical and manual review requirements~\cite{amazonADQC}. In these workflows, quality assessment connects professional principles to particular problems in a script, providing feedback that can guide revision.

However, these accessibility requirements and review structures do not extend to much of the user-generated content shared on platforms such as YouTube, TikTok, and Instagram. In the United States, for example, consumer-generated media is excluded from the video programming covered by federal audio-description requirements~\cite{FCCAudioDescription}. This contributes to the large pool of videos without AD and limits BLV viewers' access to information, entertainment, and participation in online culture~\cite{VanDaele2024MakingSummaries,Lyu2024BlindTikTokers}. Several approaches seek to expand AD coverage through community contributions~\cite{BranjeLiveDescribe:Description,YouDescribeYouDescribe.Https://www.youdescribe.org/}, human--AI authoring~\cite{yuksel2020humanintheloop,cheema2025describepro,pavel2020rescribe,liu2022crossa11y}, and automated generation~\cite{wang2021toward,ye2024mmad,Chu2024LLM-AD:System,VanDaele2024MakingSummaries}. To our knowledge, these approaches do not incorporate a dedicated QC process. As AD production expands beyond professional settings, there is a growing need for systematic methods that identify specific problems and support revision.

\subsection{Approaches to AD Quality Evaluation Beyond Professional Production}
\label{sec:ad-eval-approaches}

Automated evaluation of generated AD often focuses on individual descriptions or short clips, comparing model outputs with human-authored references using text- and vision-based similarity metrics~\cite{torabi2015using,rohrbach2015dataset,soldan2022mad,ye2024mmad,papineni2002bleu,banerjee2005meteor,vedantam2015cider,zhang2020bertscore,hessel2021clipscore}. These approaches are useful for benchmarking, but evaluating descriptions in isolation does not capture how AD fits within continuous viewing~\cite{wang2021toward,yue2025movie101v2,kala2025evaluating,khandelwal2025moment}, and high-quality references are often unavailable for user-generated videos~\cite{li2025videoa11y}.

Human evaluation better captures the viewing experience and can directly involve the intended audience. Prior work has assessed AD quality criteria~\cite{fryer2019quality,yan2024assessment,natalie2021efficacy,natalie2023feedback,pavel2020rescribe,li2025videoa11y} and audience outcomes such as understanding, enjoyment, satisfaction, usefulness, and preference~\cite{peli1996evaluating,Schmeidler2000AddingDifference,chmiel2016researching,walczak2017creative,Naraine2018ImpactsStudy,wang2021toward,li2025videoa11y}. However, aggregate ratings do not indicate which moments or problems produced an assessment. Agreement in overall ratings also does not establish that raters encountered the same problems, while disagreement reveals little about where their judgments diverged.

Some studies connect feedback to specific content. Wang et al.\ asked BLV viewers to raise their hands during Zoom viewing sessions when they encountered a problem, providing a simple way to localize concerns but not a structured QC procedure~\cite{wang2021toward}. Collaborative AD systems similarly support comments on individual descriptions, but as part of the authoring process~\cite{natalie2021efficacy,natalie2021feedback,jiang2022codesigning,jiang2023beyond}. Outside AD, structured error annotation in machine translation demonstrates the value of categorizing specific problems alongside overall quality judgments~\cite{freitag2021experts}. Together, these precedents show the value of linking judgments to specific moments and problem types, but not as a general QC process for evaluating AD across production methods.

\subsection{LLMs and VLMs as AD Evaluators}
\label{sec:model-based-eval}

LLMs and VLMs have increasingly been used to evaluate AD quality. Han et al.\ use LLMs to compare generated descriptions with expert-written references based on semantic correspondence~\cite{han2024autoad}, while VideoA11y applies a model-based evaluator across AD quality criteria~\cite{li2025videoa11y}. Both approaches rely on reference descriptions rather than evaluating AD independently within the viewing context.

Do et al.\ prompt VLMs to evaluate AD for full-length video without references and compare their ratings with accessibility experts~\cite{do2026scalable}. They found that leading VLMs matched expert ratings as closely as human raters did, but gave less actionable justifications~\cite{do2026scalable}. Venugopalan et al.\ move toward finer-grained evaluation by deriving metrics from AD guidelines and applying them to individual descriptions in context~\cite{venugopalan2025metrics}, although these judgments have not been validated against experts or BLV audiences.

More broadly, model-based evaluation research shows that structuring criteria and judgments can improve their consistency and interpretability~\cite{liu2023geval,ye2024flask,lee2025checkeval,kim2024prometheus,lee2024prometheusVision,pan2024humanCentered}, while AI judges can still exhibit bias, inconsistent reasoning, and difficulty distinguishing criteria~\cite{liu2023geval,zheng2023judging,chen2024mllmJudge}. These challenges motivate a structured approach to model-based AD evaluation, grounded in established principles and QC practices, that identifies recognizable problems at specific moments. For VLMs, such localized feedback reveals the basis of their judgments, making errors and inconsistencies more visible and interpretable.

\section{RateAD: A Structured Review Instrument for AD Quality}
\label{sec:ratead}

RateAD is a structured review instrument for identifying where an audio description track had a problem, and specifically what kind of problem occurred. Reviewers mark moments that need attention, assign one or more issue categories, and optionally explain their concerns. Two global ratings capture how well reviewers could follow the video and how much they enjoyed the AD. We implement the method in an accessible web interface and adapt its issue categories and timestamped output format for VLM evaluation.

The development of RateAD was informed by three complementary forms of expertise: (1) a blind research scientist and inventor specializing in accessible technology, whose AD experience informed the problem-focused framing and identification of recurring issues during viewing; (2) a trained audio describer with experience training novices, whose practitioner perspective informed the development of the issue categories; and (3) a blind professional AD quality-control specialist who evaluates AD as part of her work, whose feedback during piloting refined the issue categories and guided the review workflow and accessibility of the interface. We describe these contributions below at the stages of the design they informed.

\subsection{Design Motivation}
\label{sec:design-motivation}

During formative design, a blind research scientist we consulted about AD quality evaluation made two observations. First, he noted that it is often more intuitive to identify an error with a description than to assign an abstract score to how good the overall AD is. Second, as he put it, \textit{``when AD is high quality, you don't even notice it.''} Effective AD blends seamlessly into the program, whereas missing information, poor timing, unnecessary detail, and tonal mismatches can make particular moments stand out. These observations, together with established AD guidance and prior evaluation research, informed three design goals for RateAD.

\begin{enumerate}
    \item \textbf{Ground quality judgments in specific problems.}
Overall ratings of comprehension and enjoyment are valuable measures of audience experience, but do not indicate what produced that assessment or how it can be improved: the same low rating may result from any of several distinct problems occurring at different points in the video. Related evaluation research found that explicit error annotation improved inter-rater agreement over scalar ratings while identifying underlying problems~\cite{freitag2021experts}. In AD evaluation, reviewers’ most actionable feedback likewise identified specific scenes and failures beyond global ratings~\cite{do2026scalable}. RateAD therefore records specific problems as they occur while also retaining ratings of comprehension and enjoyment to capture the overall viewing experience.

\item \textbf{Preserve the multidimensional and relational nature of AD quality.}
Professional guidance defines high-quality AD through multiple interdependent considerations, including what information is selected, its accuracy and tone, when it is delivered, and its fit with the surrounding audiovisual context~\cite{Snyder2014, 2024DescribedDCMP, NationalCenterforAccessibleMedia2017AccessibleGuidelines}. These judgments are also relational: a description that is appropriate in one scene may be redundant, mistimed, or insufficient in another. AD should therefore be evaluated within the complete program rather than as isolated description text. We designed RateAD to preserve these dimensions by expressing them as recognizable problem types encountered while experiencing the complete program.

\item \textbf{Support efficient evaluation during viewing.}
Comprehensive evaluation can be difficult to apply consistently when many criteria must be considered simultaneously. Fresno et al.\ show that the amount and presentation of descriptive information affect audience recall, highlighting the role of memory demands in AD reception~\cite{fresno2014less}. Applying multiple evaluation criteria adds further load; prior AD evaluation found that rating six quality dimensions across full videos was cognitively demanding~\cite{do2026scalable}. RateAD instead allows raters to watch continuously and flag issues when something stands out, rather than evaluating every description or quality dimension in turn.
\end{enumerate}

\subsection{Translating AD Quality into Issue Categories}
\label{sec:localized-flags}

The initial categories drew on a blind scientist's experience evaluating and consuming AD, including recurring problems he encountered while watching described content. We grounded these observations in professional AD guidance and prior research concerning relevance and conciseness, sufficient visual information, timing and delivery, factual accuracy, and stylistic fit~\cite{Snyder2014,fryer2016introduction,2024DescribedDCMP,iso20071_21,pavel2020rescribe}. We then refined the categories in consultation with a trained audio describer who also trains novice describers. Informed by her experience and prior literature, the resulting categories also capture problems observed in AD produced by novice describers and AI systems~\cite{natalie2023feedback,li2025videoa11y,cheema2025describenow}. This process resulted in five issue categories.

Next, we reviewed the categories with a blind professional QC specialist to assess whether they reflected problems she encounters in her QC workflow. She found that the flags covered the AD-related issues she typically evaluates. She further recommended adding \textbf{Technical Issue} to distinguish problems with the RateAD interface or playback system, such as text-to-speech (TTS) glitches, audio dropouts, or rendering errors, from problems with the AD itself. We also added \textbf{Other}, which requires an explanatory note, to capture issues outside the defined categories that might arise as RateAD was used by a broader pool of raters.

In defining \textbf{Not Factual}, we distinguished factual incorrectness from subjectivity, a distinction both the describer and the QC specialist raised in consultation. Although AD guidance has traditionally emphasized objective description, prior work recognizes that selecting and expressing visual information necessarily involves interpretation~\cite{schaefferlacroix2023beyond,luquecolmenero2024subjectivity,romeromunoz2023multimodal}. We therefore treated editorializing as Not Factual only when an interpretation went beyond what the audiovisual content reasonably supported, rather than treating subjectivity itself as a problem.

Table~\ref{tab:flag-definitions} summarizes the flags and their definitions.

\begin{table*}[h]
  \caption{The seven flag categories with the verbatim definitions shown to raters. The first five are derived from AD guidance and
  prior research; the last two were added after consultation with a QC specialist.}
  \Description{A three-column table listing the seven flag categories raters can select, with columns for the flag name, the audio description quality aspects it covers, and the verbatim definition shown in the interface. The five diagnostic flags come first: Over-described, Under-described, Timing conflict, Not factual, and Mismatched tone. Two instrument-level flags follow: Technical issues, for interface and playback problems, and Other, which requires a written note.}
  \label{tab:flag-definitions}
  \small
  \begin{tabular}{@{}
      >{\raggedright\arraybackslash}p{0.13\linewidth}
      >{\raggedright\arraybackslash}p{0.28\linewidth}
      >{\raggedright\arraybackslash}p{0.50\linewidth}@{}}
    \toprule
    \textbf{Flag} & \textbf{Quality aspect} & \textbf{RateAD Definitions} \\
    \midrule
    Over-described & Relevance, conciseness, non-redundancy~\cite{2024DescribedDCMP,netflixADStyle} & The description says more than the moment needs. It may be too wordy, explain something obvious, or describe sounds or dialogue the audience can already hear. \\
    \addlinespace
    Under-described & Completeness, prioritization~\cite{2024DescribedDCMP,netflixADStyle,ituT70121} & The description leaves out information needed to follow what is happening, or there is a long stretch without description when one was needed. \\
    \addlinespace
    Timing conflict & Timing, placement, description method~\cite{2024DescribedDCMP,netflixADStyle,NationalCenterforAccessibleMedia2017AccessibleGuidelines,ituT70121} & The description overlaps dialogue or important audio, comes too early or too late, or uses inline description when extended description was needed, or vice versa. \\
    \addlinespace
    Not factual & Accuracy, objectivity~\cite{2024DescribedDCMP,netflixADStyle} & The description names the wrong object, action, or person; describes something that is not there; or adds too much editorializing. \\
    \addlinespace
    Mismatched tone & Style, tone, audience fit~\cite{2024DescribedDCMP,netflixADStyle,ituT70121} & The tone or vocabulary does not match the content, or feels inappropriate for the scene. \\
    \midrule
    Technical issues & Interface or playback system issues & Technical errors, such as text-to-speech glitches, audio drops, or rendering issues. \\
    \addlinespace
    Other & Catch-all (note required) & A problem not covered by the options above. Describe it in the note; the note is required for this option. \\
    \bottomrule
  \end{tabular}
\end{table*}

\subsection{RateAD Interface and Review Workflow}
\label{sec}

\begin{figure*}[h]
\centering
\includegraphics[width=0.95\linewidth]{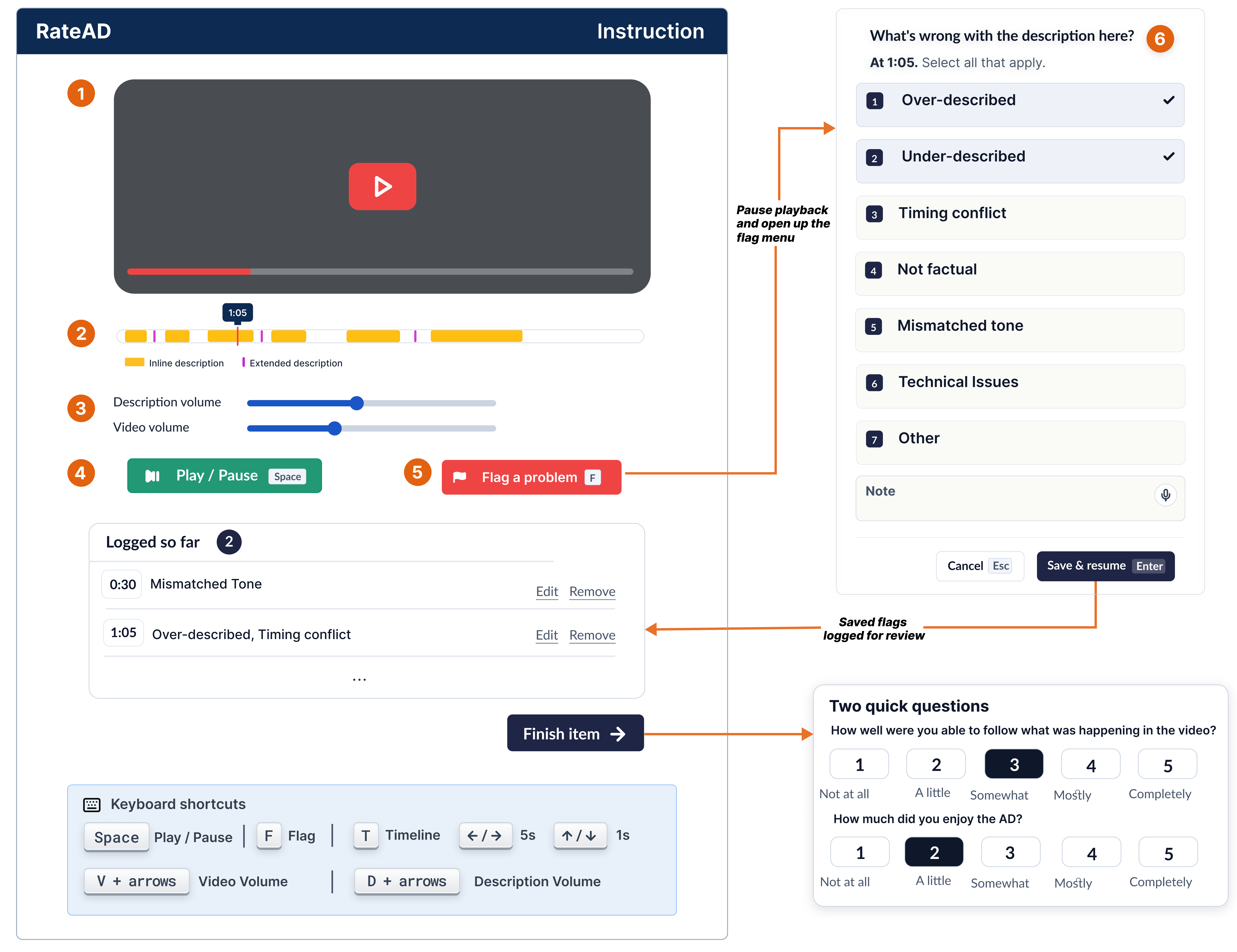}
\caption{The RateAD review interface. The main review screen contains (1) the video player, (2) a timeline marking inline and extended descriptions, (3) independent volume controls for the description and source audio, (4) \textit{Play/Pause}, and (5) \textit{Flag a problem}. Flagging pauses playback and opens a menu at the current timestamp, where raters select from (6) seven issue categories and may provide (7) an optional note through text or speech input. Each category is accompanied by a definition in the interface; these definitions are omitted from the figure for readability and are provided in Table~\ref{tab:flag-definitions}. Saved flags appear in (8) \textit{Logged so far} and can be revisited, edited, or removed. Selecting (9) \textit{Finish item} opens two global 5-point questions about the viewing experience.}
\Description{An annotated mockup of the RateAD web interface, arranged as a large main review panel on the left and two pop-up panels on the right, with orange arrows showing how one leads to the next. Numbered orange circles mark the nine features listed in the caption.
The main panel has a dark blue header reading RateAD on the left and Instruction on the right. Below it, the video player (1) shows a grey video frame with a red play button and a red progress bar. The timeline (2) is a horizontal strip of colored blocks with a timestamp bubble reading 1:05; a legend identifies yellow blocks as inline descriptions and purple blocks as extended descriptions. Two labeled sliders (3) set Description volume and Video volume independently. A green Play / Pause button (4) and a red Flag a problem button (5) sit side by side, each showing its keyboard shortcut as a small key badge, Space and F respectively. Beneath them, the Logged so far panel (8) holds two saved flags, one at 0:30 for Mismatched Tone and one at 1:05 for Over-described and Timing conflict, each with Edit and Remove links. A dark Finish item button (9) sits below, and a Keyboard shortcuts box at the bottom lists Space for Play/Pause, F for Flag, T for Timeline, Left and Right arrows for 5-second seeks, Up and Down arrows for 1-second seeks, and V or D held with the arrow keys for video and description volume.
An orange arrow from Flag a problem, labeled pause playback and open up the flag menu, leads to the flag menu (6) at the top right. The menu is headed What's wrong with the description here? and notes At 1:05, select all that apply. It lists the seven categories in order, numbered 1 through 7: Over-described, Under-described, Timing conflict, Not factual, Mismatched tone, Technical Issues, and Other. In this example the first two are checked. Below them is an optional Note field (7) with a microphone icon for speech input, and Cancel and Save and resume buttons, each labeled with the Escape and Enter keys. A second orange arrow, labeled saved flags logged for review, runs from the menu back to the Logged so far panel.
A third arrow from Finish item leads to the Two quick questions panel at the bottom right, which asks how well the viewer could follow what was happening in the video and how much they enjoyed the AD. Each question offers a 5-point scale labeled Not at all, A little, Somewhat, Mostly, and Completely; in this example the first question is answered 3 and the second 2.}
\label{fig:interface}
\end{figure*}

RateAD captures two pieces of information when a problem is encountered: \textit{where} it occurred and \textit{what} was wrong. We implemented this interaction as a web application for our evaluation (Figure~\ref{fig:interface}), which supports continuous viewing while allowing raters to attach one or more issues to a specific point in the program.

The review screen presents the source YouTube video and AD as synchronized audio tracks, following the playback model used by YouDescribe. \textit{Inline} descriptions play while the source video continues, whereas \textit{Extended} descriptions pause the video for longer narration and resume playback when the description finishes. The timeline beneath the player (2) indicates where descriptions occur, with inline descriptions shown in yellow and extended descriptions in purple, allowing raters to revisit particular portions of the program. Independent volume controls (3) adjust the relative levels of the source video and AD, while a single \textit{Play/Pause} control (4) pauses or resumes both together and can also be activated with \keys{Space}.

When a rater encounters a problem, selecting \textit{Flag a problem} (5), or pressing \keys{F} from anywhere on the page, pauses playback and records the current timestamp, establishing \textit{where} the issue occurred. The flag menu then asks \textit{what} is wrong at that point. Raters can select one or more of the seven issue categories (6), each accompanied by its definition, and may optionally provide a note (7) through text or speech input; a note is required only for \textit{Other}. The same interaction can also flag an undescribed point, such as a long stretch with little source audio or AD that leaves the viewer without enough context to follow what is happening. Saved flags appear in \textit{Logged so far} (8), where they can be edited, removed, or selected to return to the associated point in the video.

Feedback from the blind QC specialist further refined the review process. She found the playback \keys{Space} and flagging \keys{F} controls useful, but emphasized the need for quick access to the timeline and audio controls, especially when replaying short segments to pinpoint problems. Based on this feedback, we added shortcut \keys{T} to move focus directly to the timeline slider, where the Left and Right Arrow keys seek by 5 seconds and the Up and Down Arrow keys by 1 second. We also added keyboard controls for adjusting audio levels: holding \keys{V} while using the arrow keys adjusts the source-video volume, while holding \keys{D} adjusts the description volume. Her feedback also informed a dedicated keyboard section in the written instructions, giving raters a quick reference for navigating the interface. The full written \textbf{Instructions}, including a dedicated list of keyboard commands, are provided in Appendix~\ref{app:instructions} and remain accessible throughout the review process.

After completing the flagging process, reviewers select \textit{Finish item} (9), which presents two 5-point questions about the viewing experience as a whole: how well they could follow the video with the AD and how much they enjoyed the AD. These ratings complement the time-stamped flags by capturing the overall viewing experience.

Although implemented as a research interface, RateAD's issue-based approach can extend to AD authoring, QC, or delivery platforms by recording the location of an issue and a structured account of what is wrong. This representation also provides a common output format for human and automated evaluation, allowing both human and VLM raters to identify specific problems in a form that can support review and revision.

\section{Evaluation set}

\subsection{Videos}
\label{sec:videos}
\begin{figure*}[h]
\centering

% Row 1: How-to and educational content
\begin{subfigure}[t]{0.19\linewidth}
    \centering
    \includegraphics[width=\linewidth]{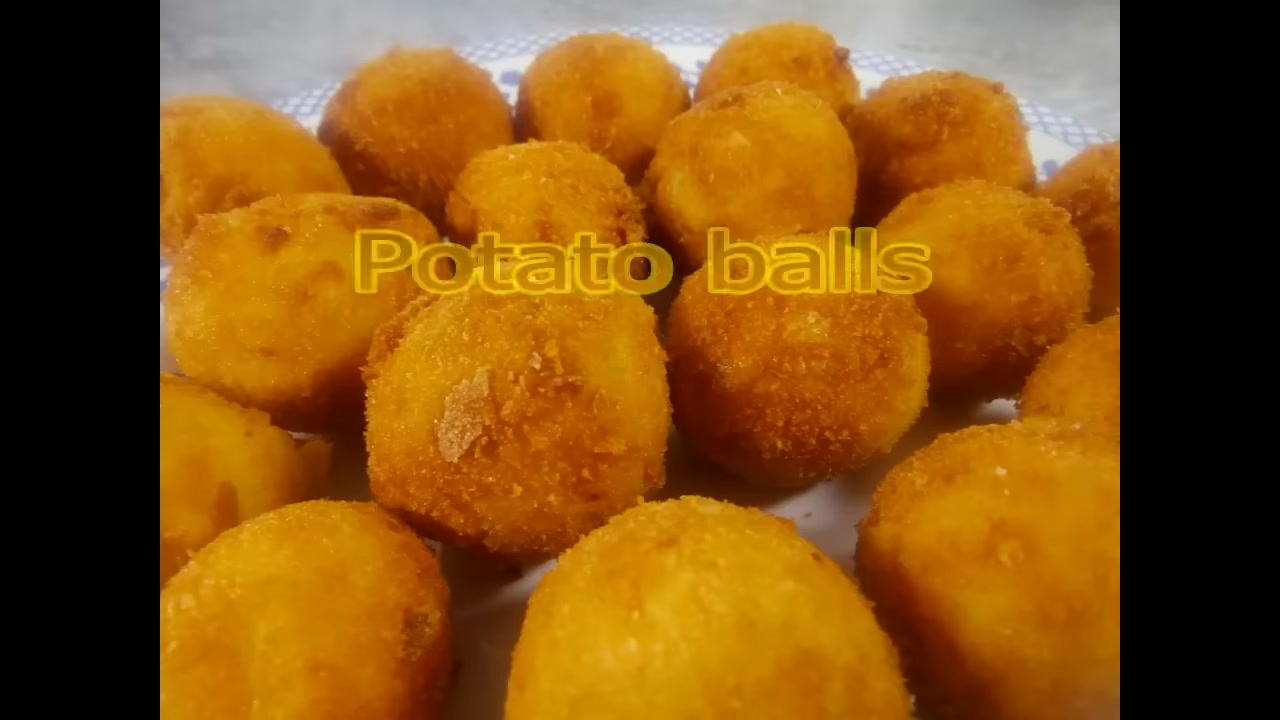}
    \caption{\textit{Potato Balls}\\
    \small Potato Balls recipe -- Cooking videos to make at home (2:17)}
\end{subfigure}
\hfill
\begin{subfigure}[t]{0.19\linewidth}
    \centering
    \includegraphics[width=\linewidth]{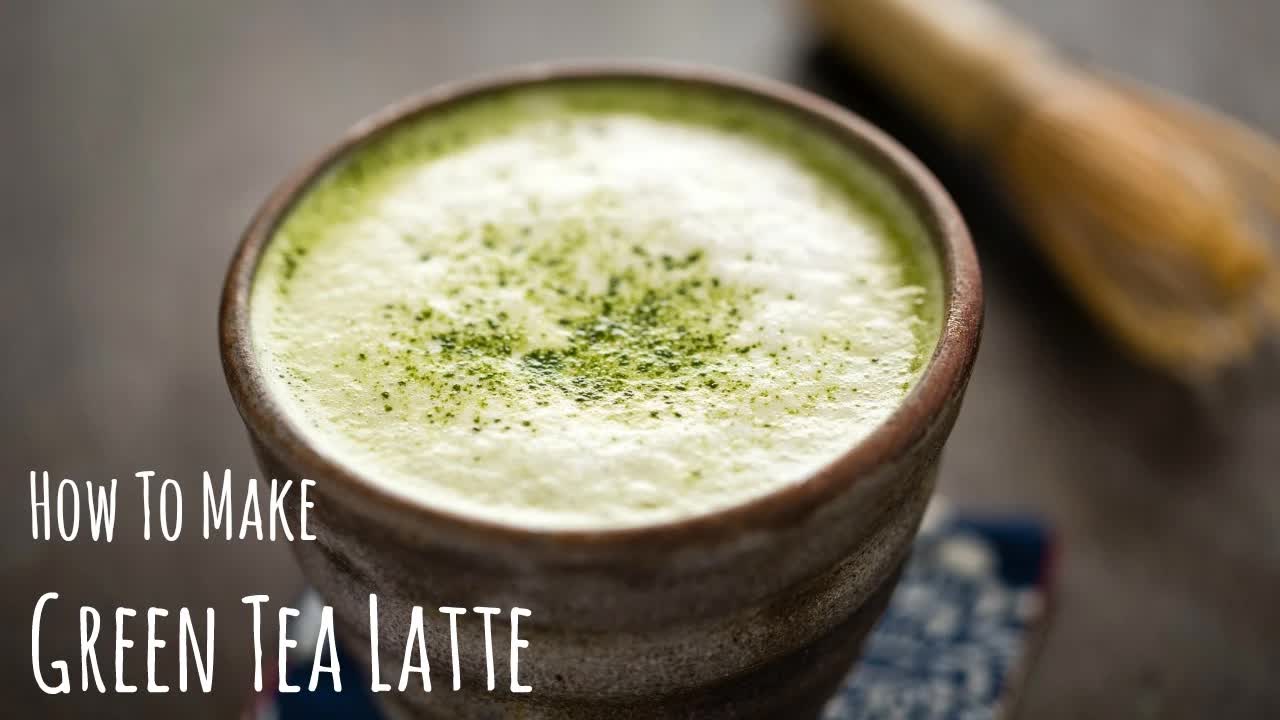}
    \caption{\textit{Matcha Latte}\\
    \small How to Make Matcha Latte (Green Tea Recipe) (1:27)}
\end{subfigure}
\hfill
\begin{subfigure}[t]{0.19\linewidth}
    \centering
    \includegraphics[width=\linewidth]{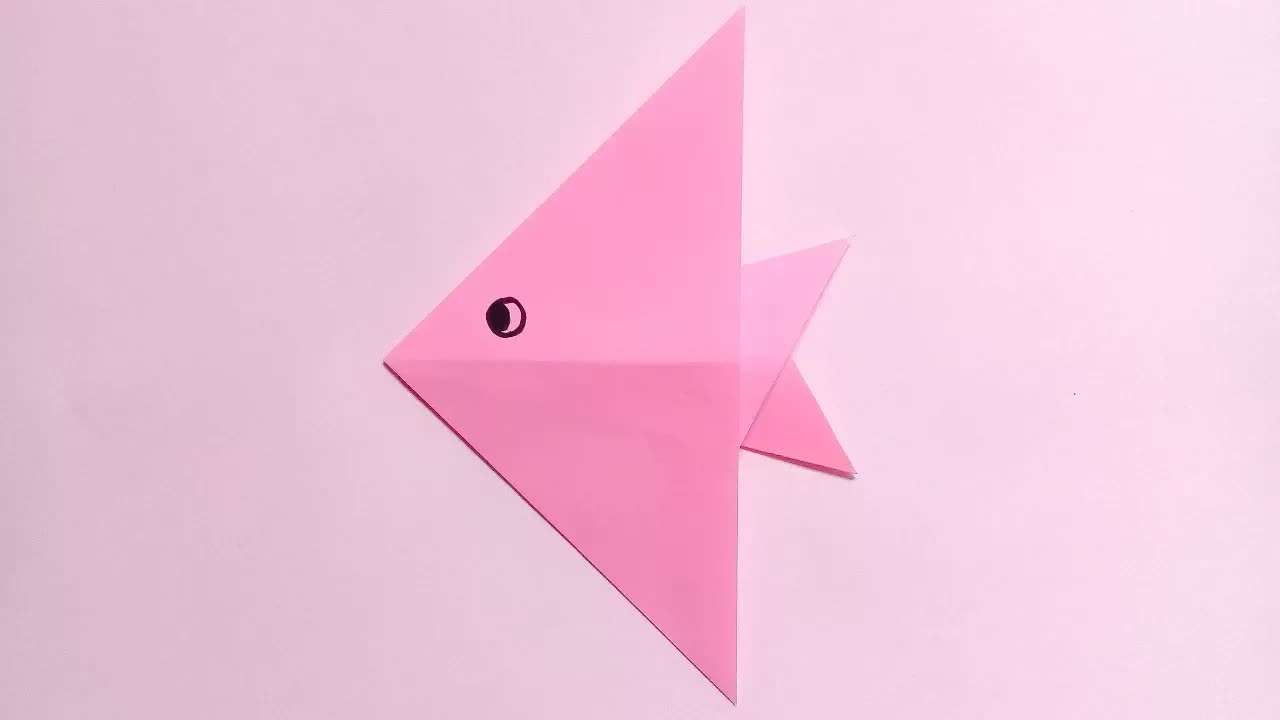}
    \caption{\textit{Origami Fish}\\
    \small origami fish easy for kids (1:53)}
\end{subfigure}
\hfill
\begin{subfigure}[t]{0.19\linewidth}
    \centering
    \includegraphics[width=\linewidth]{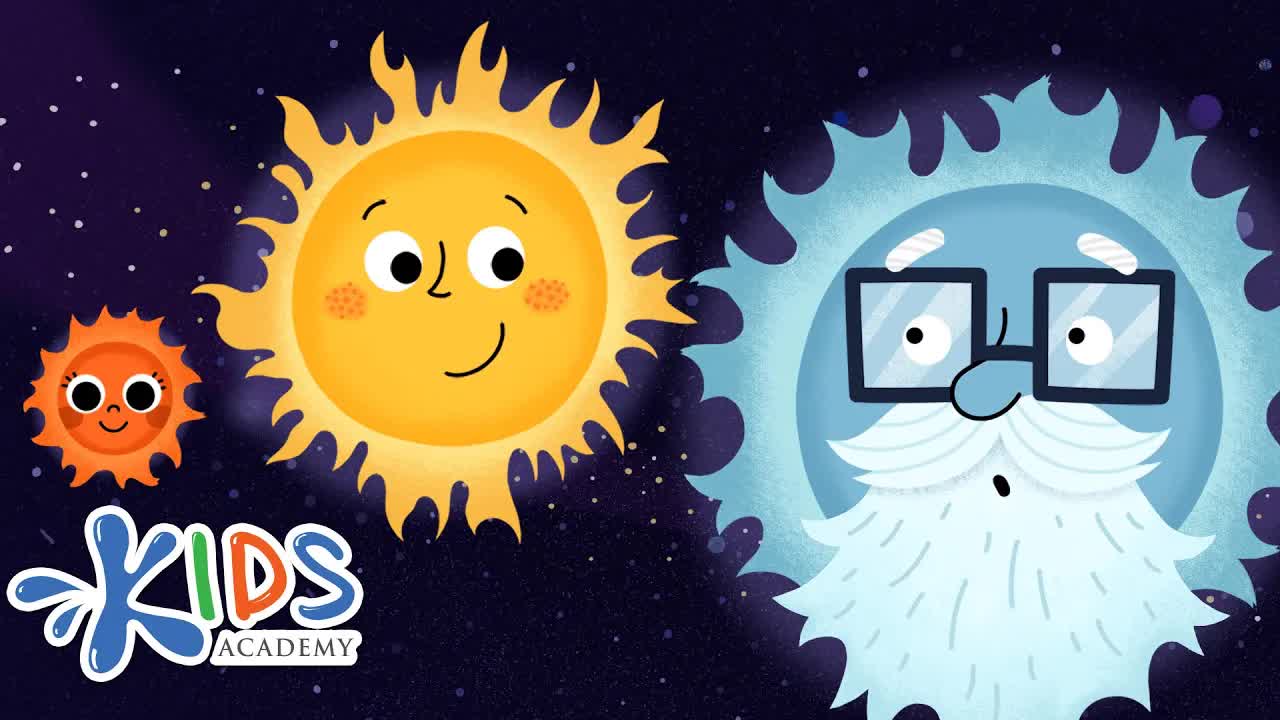}
    \caption{\textit{Our Sun}\\
    \small Our Sun \textbar{} Science videos for kids \textbar{} Kids Academy (2:31)}
\end{subfigure}
\hfill
\begin{subfigure}[t]{0.19\linewidth}
    \centering
    \includegraphics[width=\linewidth]{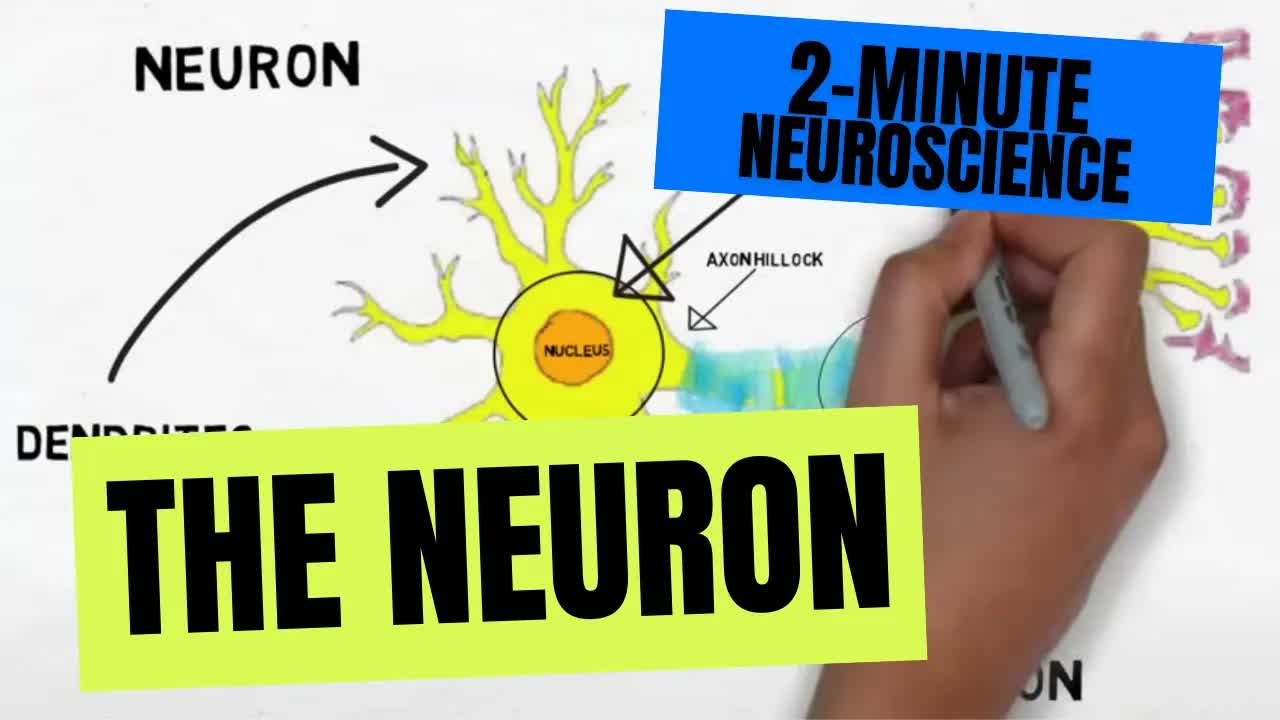}
    \caption{\textit{The Neuron}\\
    \small 2-Minute Neuroscience: The Neuron (1:47)}
\end{subfigure}

\vspace{0.8em}

% Row 2: Animals and entertainment
\begin{subfigure}[t]{0.19\linewidth}
    \centering
    \includegraphics[width=\linewidth]{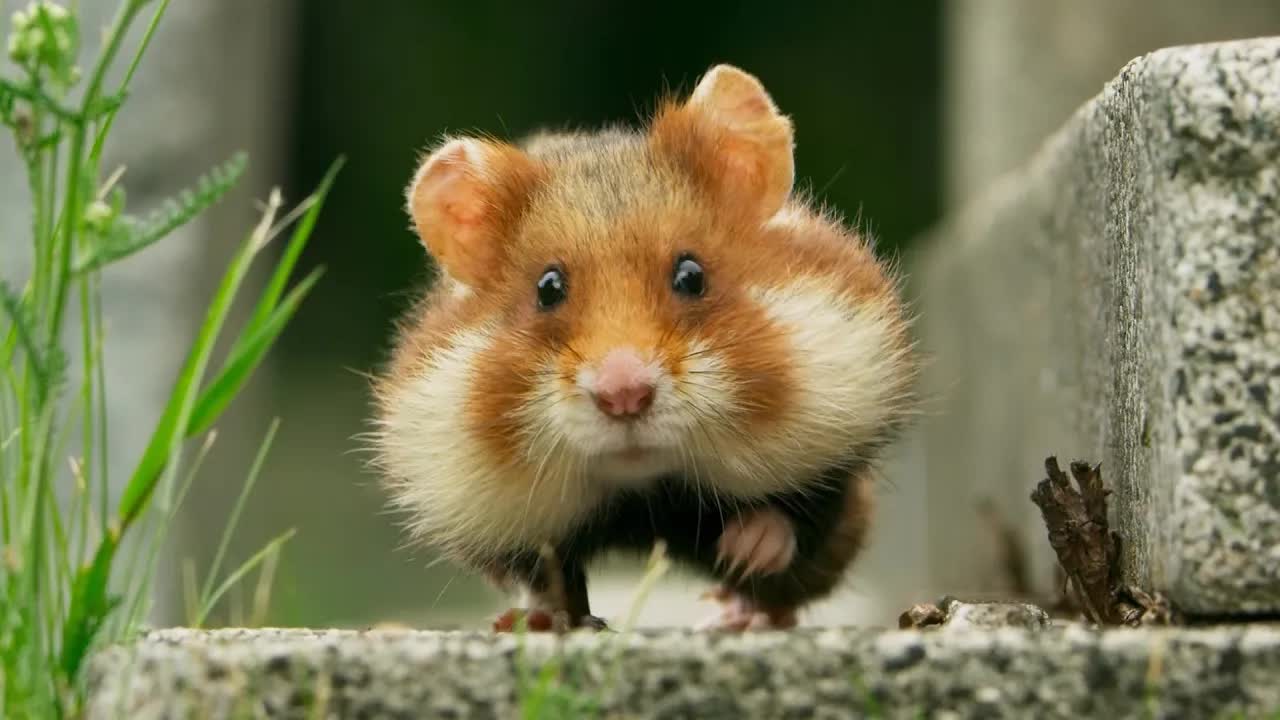}
    \caption{\textit{Wild Hamster}\\
    \small Wild Hamster Has A Graveyard Feast \textbar{} Seven Worlds, One Planet \textbar{} BBC Earth (2:55)}
\end{subfigure}
\hfill
\begin{subfigure}[t]{0.19\linewidth}
    \centering
    \includegraphics[width=\linewidth]{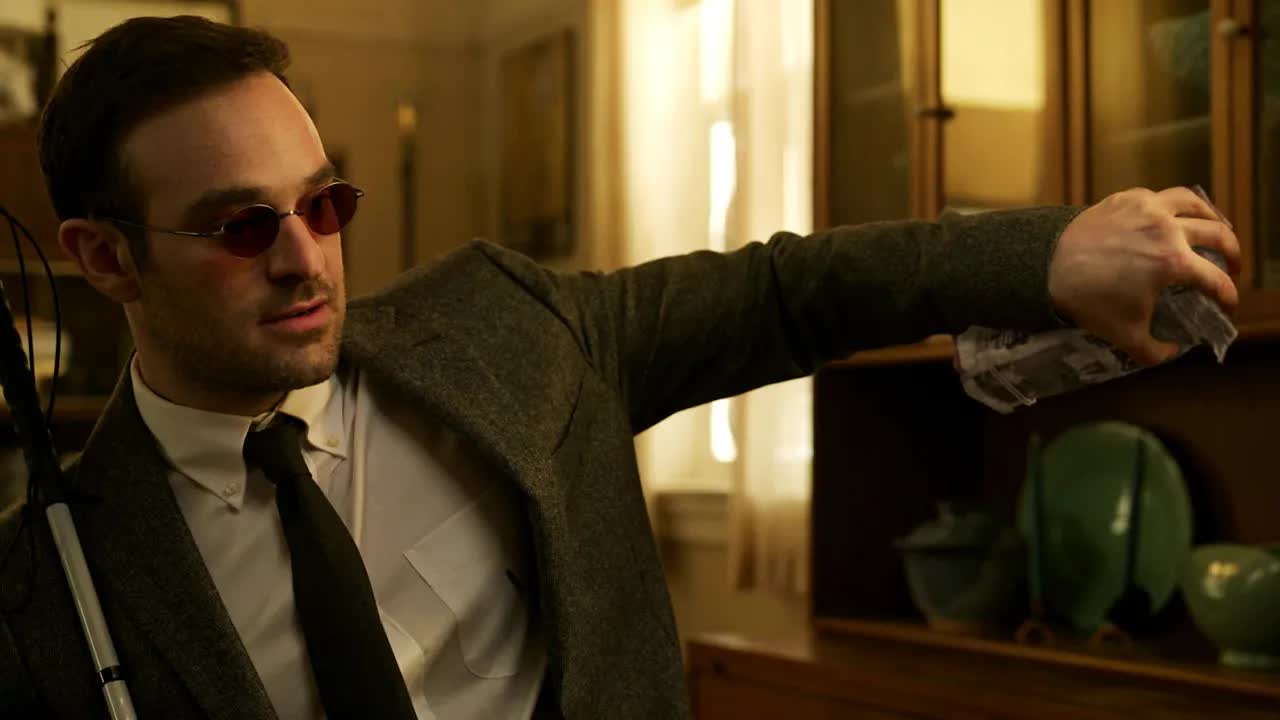}
    \caption{\textit{Spider-Man}\\
    \small ``I'm a Really Good Lawyer'' Scene -- Spiderman: No Way Home (2:15)}
\end{subfigure}
\hfill
\begin{subfigure}[t]{0.19\linewidth}
    \centering
    \includegraphics[width=\linewidth]{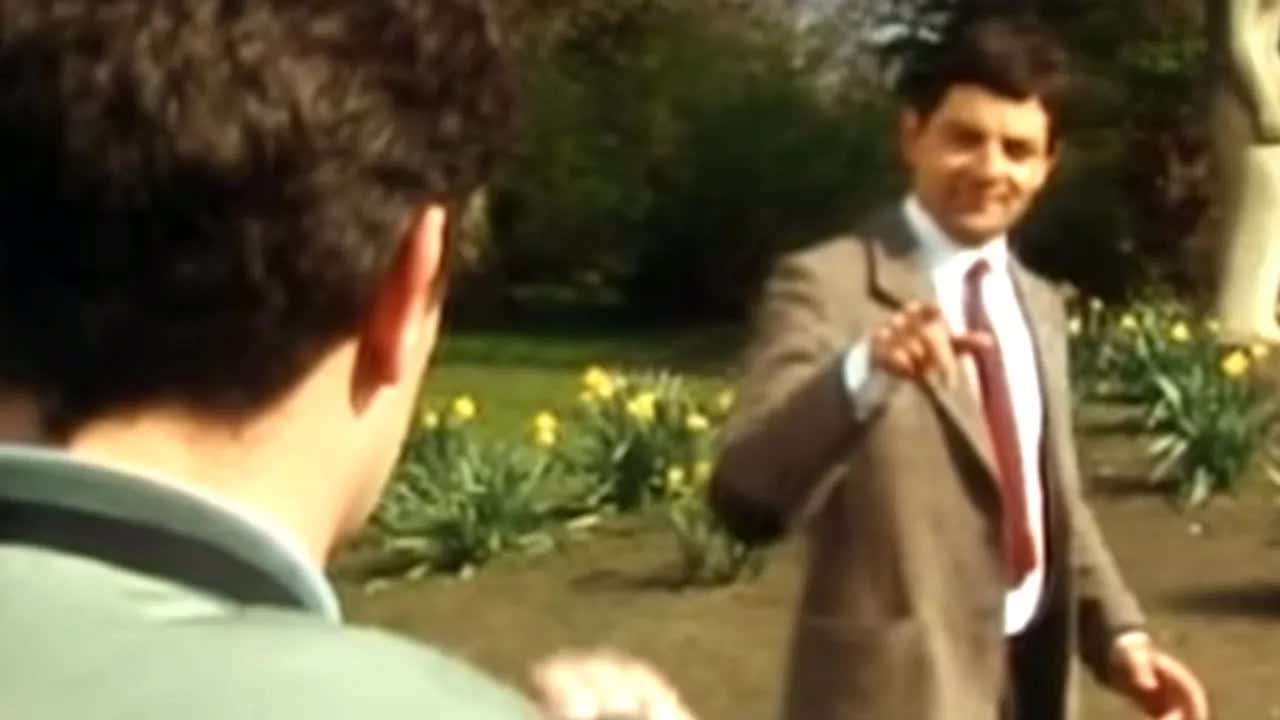}
    \caption{\textit{Mr. Bean}\\
    \small Camera Thief \textbar{} Mr. Bean Official Cartoon (3:44)}
\end{subfigure}
\hfill
\begin{subfigure}[t]{0.19\linewidth}
    \centering
    \includegraphics[width=\linewidth]{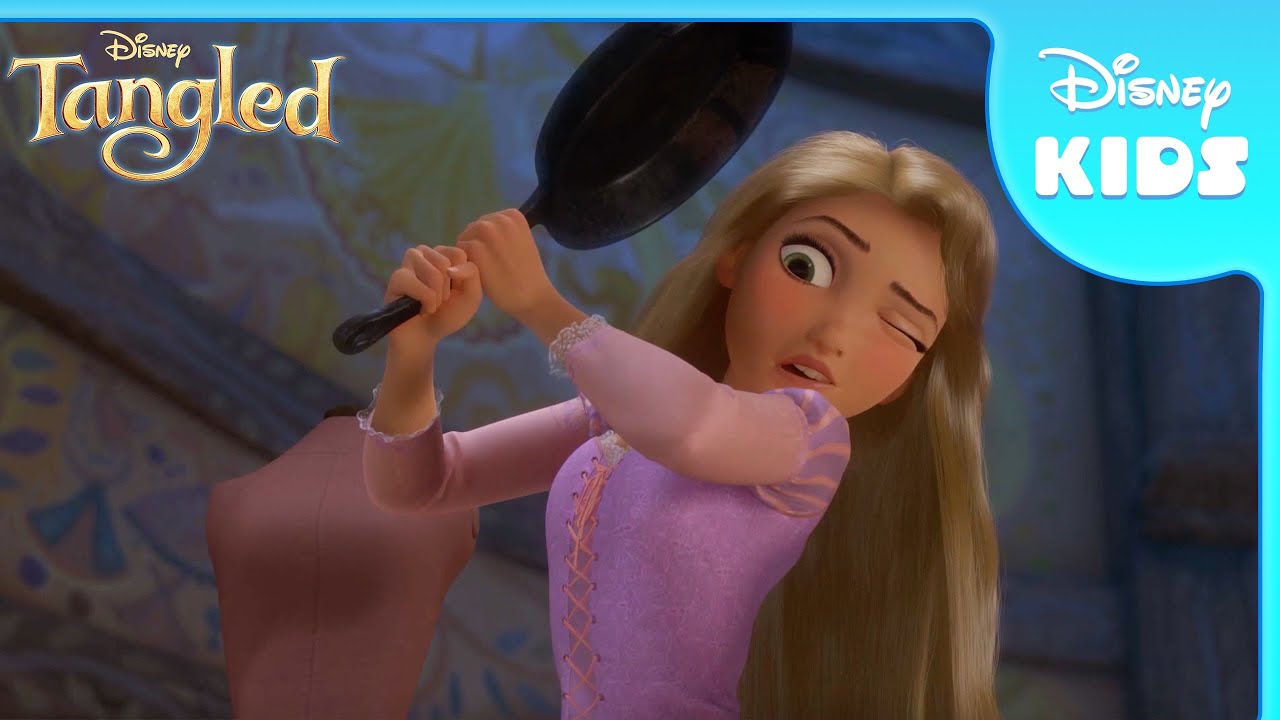}
    \caption{\textit{Tangled}\\
    \small Flynn Rider Meets Rapunzel\ldots{} and Her Frying Pan! \textbar{} Tangled \textbar{} Disney Kids (2:19)}
\end{subfigure}
\hfill
\begin{subfigure}[t]{0.19\linewidth}
    \centering
    \includegraphics[width=\linewidth]{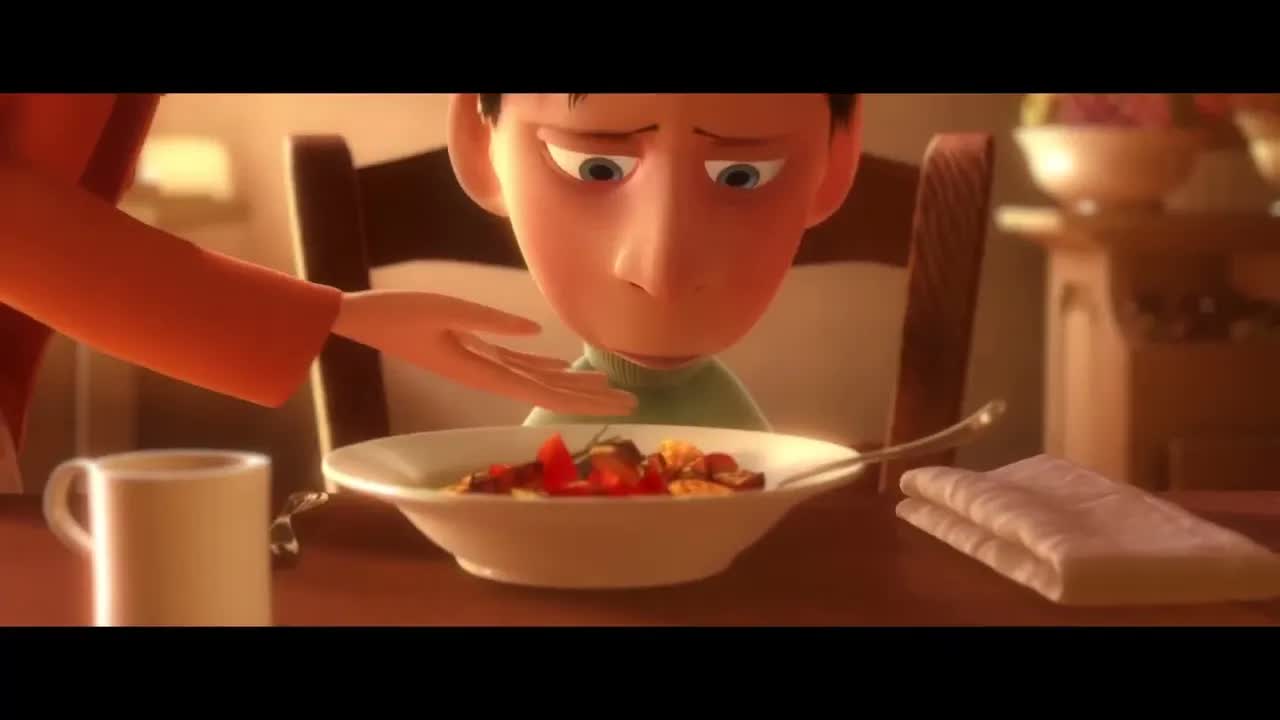}
    \caption{\textit{Ratatouille}\\
    \small Anton Ego Tastes Ratatouille -- Flashback Scene (HD) (1:13)}
\end{subfigure}

\caption{The ten YouTube videos in our evaluation set. Each thumbnail is
shown with the shortened title used throughout the paper, followed by the
full YouTube title and video duration.}
\Description{A grid of ten YouTube video thumbnails arranged in two rows of five, labeled (a) through (j). Each thumbnail appears above its shortened title in italics, the full YouTube title, and the duration in parentheses.
The top row: (a) Potato Balls, a close-up photograph of golden deep-fried potato balls piled on a dark surface, from Potato Balls recipe, Cooking videos to make at home, 2 minutes 21 seconds. (b) Matcha Latte, an overhead photograph of a pale green matcha latte in a glass cup with a bold caption reading How To Make Green Tea Latte, from How to Make Matcha Latte, Green Tea Recipe, 1 minute 23 seconds. (c) Origami Fish, a folded pink paper fish photographed flat against a pale pink background, from origami fish easy for kids, 1 minute 48 seconds. (d) Our Sun, a children's cartoon illustration of a smiling yellow sun beside a blue cartoon character, from Our Sun, Science videos for kids, Kids Academy, 2 minutes 28 seconds. (e) The Neuron, a green and yellow diagram of a nerve cell labeled THE NEURON with a blue 2-Minute Neuroscience badge, from 2-Minute Neuroscience: The Neuron, 1 minute 47 seconds.
The bottom row: (f) Wild Hamster, a wildlife photograph of a hamster standing upright in tall grass, from Wild Hamster Has A Graveyard Feast, Seven Worlds One Planet, BBC Earth, 2 minutes 54 seconds. (g) Spider-Man, a dimly lit live-action scene of a man in a dark suit and sunglasses indoors, from the I'm a Really Good Lawyer scene in Spider-Man: No Way Home, 1 minute 49 seconds. (h) Mr. Bean, a live-action scene of a man in a suit and narrow tie standing outdoors among green foliage, from Camera Thief, Mr. Bean Official Cartoon, 3 minutes 39 seconds. (i) Tangled, an animated scene of Rapunzel holding a frying pan, carrying the Tangled logo and Disney Kids branding, from Flynn Rider Meets Rapunzel and Her Frying Pan, 2 minutes 20 seconds. (j) Ratatouille, an animated scene of a thin figure seated at a table before a plated dish, from Anton Ego Tastes Ratatouille, Flashback Scene, 1 minute 10 seconds.
Together the thumbnails span cooking, crafts, children's science, wildlife documentary, live-action film, and animated film, in a mix of photographic, illustrated, and animated visual styles.
}
\label{fig:study-videos}
\end{figure*}

Our evaluation set consists of ten short YouTube videos drawn from YouDescribe~\cite{YouDescribeYouDescribe.Https://www.youdescribe.org/}, a public platform where BLV users request audio descriptions for YouTube content. We selected the videos to capture variation along three dimensions: content category, intended audience, and description difficulty. For readability, we refer to the videos using shortened titles throughout the paper; Figure~\ref{fig:study-videos} shows the full YouTube titles and durations.

First, the set spans categories that are commonly requested on YouDescribe, including recipes (\textit{Potato Balls} and \textit{Matcha Latte}), arts and crafts (\textit{Origami Fish}), educational content (\textit{Our Sun} and
\textit{The Neuron}), pets and animals (\textit{Wild Hamster}), and entertainment across different genres and formats (\textit{Spider-Man}, \textit{Mr. Bean}, \textit{Tangled}, and \textit{Ratatouille}). Grounding the set in these categories ensured the evaluation covered the content BLV users actually request but that professional AD rarely reaches.

Second, the videos vary in their intended audiences and viewing purposes. Some are produced specifically for children, such as \textit{Our Sun}, while others are intended for general audiences. The set also spans different viewing purposes, from entertainment and practical how-to content to more specialized educational and instructional material.

Third, the videos vary in their description demands, based on feedback from our trained describer consultant. For example, the recipe videos are comparatively straightforward to describe, whereas \textit{Origami Fish} requires precise communication of spatial actions and \textit{The Neuron} combines dense visual diagrams with ongoing narration. This variation allowed us to evaluate AD across content posing different challenges for selecting, timing, and conveying visual information.

We kept the videos short so that participants could review the full set in a single session. Video lengths ranged from 1 minute 13 seconds to 3 minutes 44 seconds, with a mean duration of approximately 2 minutes 14 seconds (22.3 minutes in total).

\subsection{Audio Description}

The ten videos use AD created in four ways: Minimal-Prompt AI, Guideline + Context AI, Guideline + Context AI followed by human-in-the-loop (HITL) revision, and trained-describer AD. We included descriptions produced in different ways to expose raters to a range of AD in the evaluation set, rather than to compare the effectiveness of the production methods. We did not systematically match description methods to video type or difficulty. Table~\ref{tab:ad-set} summarizes the description method used for each video.

\begin{table*}[h]
\centering
\caption{Videos and audio descriptions included in the evaluation set, grouped by description method.}
\Description{A seven-column table listing the ten videos in the evaluation set, numbered 1 to 10 and grouped by the method used to produce their audio description. Columns give the number, shortened video title, running length, AD source, word count, and the number of inline and extended description clips. The four AD sources appear in order: Minimal-Prompt AI for four videos, Guideline plus Context AI for two, Guideline plus Context plus human-in-the-loop for two, and Trained Describer for two. Extended clips are concentrated in the Minimal-Prompt AI rows and absent from all but one of the others.}
\label{tab:ad-set}
\small
\begin{tabular}{clclrrrr}
\toprule
\textbf{\#} &
\textbf{Video} &
\textbf{Length} &
\textbf{AD source} &
\textbf{Word Count} &
\textbf{Inline Clips} &
\textbf{Extended Clips} \\
\midrule

1 & \textit{Potato Balls} & 2:17 & Minimal-Prompt AI & 496 & 26 & 24 \\
2 & \textit{Tangled} & 2:19 & Minimal-Prompt AI & 288 & 16 & 6 \\
3 & \textit{The Neuron} & 1:47 & Minimal-Prompt AI & 273 & 1 & 29 \\
4 & \textit{Our Sun} & 2:31 & Minimal-Prompt AI& 490 & 4 & 39 \\

\midrule

5 & \textit{Origami Fish} & 1:53 & Guideline + Context AI & 355 & 9 & 0 \\
6 & \textit{Spider-Man} & 2:15 & Guideline + Context AI
& 102 & 10 & 1 \\

\midrule

7 & \textit{Matcha Latte} & 1:27 & Guideline + Context + HITL
 & 249 & 24 & 0 \\
8 & \textit{Wild Hamster} & 2:55 & Guideline + Context + HITL
 & 478 & 25 & 0 \\

\midrule

9 & \textit{Mr. Bean} & 3:44 & Trained Describer
 & 541 & 30 & 0 \\
10 & \textit{Ratatouille} & 1:13 & Trained Describer
 & 162 & 17 & 0 \\

\bottomrule
\end{tabular}
\end{table*}

\subsubsection{AI-Generated AD}
\label{sec:ai-generated ad}
Both AI methods generate descriptions one scene at a time using Gemini 3 Flash \cite{gemini3flash}. We first extract video frames with FFmpeg \cite{ffmpeg} and compute a CLIP \cite{radford2021clip} embedding for each frame. A new scene begins when the cosine similarity between consecutive frame embeddings falls below 0.85.

\paragraph{Minimal-Prompt AI}
For each scene, Gemini 3 Flash receives the corresponding video segment with the prompt \textit{``Describe the scene.''} The model is not given AD guidelines, video metadata, a transcript of the source audio, or descriptions generated for previous scenes. We use this as the minimal-prompt AI condition.

\paragraph{Guideline + Context AI}
The same segmented video scenes are used for the Guideline + Context AI method, but the model receives additional instructions and information. The prompt includes AD guidance drawn from established practices~\cite{2024DescribedDCMP,NationalCenterforAccessibleMedia2017AccessibleGuidelines,YouDescribeYouDescribe.Https://www.youdescribe.org/}. We transcribe the source audio using Whisper-large-v3 \cite{radford2023whisper} and provide Gemini 3 Flash with the video metadata, the transcript for the current scene, and descriptions generated for previous scenes. The prompt also instructs the model not to repeat information that is available from the source audio or has been described in an earlier scene.

After generating the descriptions, we make another pass to determine how they should fit around the source audio. Descriptions that fit within available gaps are placed as inline AD. Descriptions that do not fit are considered for extended AD. Each proposed extended description is then evaluated again to determine whether its information is necessary. Descriptions judged unnecessary are removed, while necessary descriptions are retained as extended AD.

\subsubsection{AI with Human Revision}

A member of the research team further revised descriptions produced by the Guideline + Context AI method using YouDescribe's authoring and editing tool~\cite{do2025youdescribe}. The editor had two years of experience in assistive technology research and was a regular YouDescribe volunteer who had received training in the AD conventions provided to novice describers by the platform. The editor was not a professional audio describer.

The editor first watched each video with the AI-generated AD in its entirety while noting descriptions that needed revision. They then edited the descriptions for clarity, word choice, and tone; adjusted their timing to better align with the corresponding visual events and avoid dialogue; and reviewed whether inline and extended descriptions were appropriately used. The revised descriptions were then finalized for the study.

\subsubsection{Trained-Describer AD}

The remaining two videos use scripts produced by trained audio describers. For \textit{Mr. Bean}, we selected an existing description available through YouDescribe that was written by a describer with professional AD training and experience. We retained the original script and timing but replaced the recorded narration with synthesized speech to keep voice delivery consistent with the other study videos.

For \textit{Ratatouille}, we selected a short segment from a professionally produced AD track. We manually transcribed the description script and preserved the timing of the original descriptions when preparing the study track. As with \textit{Mr. Bean}, we replaced the original human narration with synthesized speech.

\subsubsection{Speech synthesis.}
We synthesized all final AD tracks using the same Google Cloud Text-to-Speech (TTS)~\cite{googletts} voice to keep narration consistent across description sources. Although BLV audiences generally prefer recorded human narration~\cite{fernandez2015text,walczak2018vocal,jankowska2022intonation,fryer2016introduction}, using a single synthetic voice controlled for differences in narration, allowing ratings to focus on the content and timing of the AD.

\section{Evaluation}
\subsection{Human Evaluation}
\subsubsection{Consultant Groups}

We recruited 23 paid consultants: 15 blind audience reviewers, four blind professional AD quality-control specialists, and four sighted accessibility experts. Including both blind and sighted reviewers follows prior work emphasizing their complementary contributions to AD assessment~\cite{yan2025assessment}.

The audience consultants were recruited as people who regularly watch content with AD rather than as professional QC specialists. Their inclusion reflects the importance of audience experience and prior evidence that preferences for descriptive content, level of detail, and delivery vary across viewers and viewing contexts~\cite{chmiel2022homogenous,jiang2024contextDependent,natalie2024customization}.

The four professional QC specialists were blind AD professionals with experience conducting quality control and consultation for film, television, streaming, and live or theatrical productions. Their work included reviewing AD scripts and recorded tracks, advising on description quality, and contributing to AD production and accessibility workflows. One of these specialists also served as the formative QC consultant who provided feedback during the development of RateAD (Section~\ref{sec:ratead}).

The four sighted accessibility experts had substantial professional experience in audio description and nonvisual accessibility. Two were professional audio describers with experience in AD writing, narration, training, and consultation across film, television, and live performance. One had more than two decades of experience in blindness accessibility and accessible design, including tactile graphics and maps, while another was a certified orientation and mobility specialist with professional and research experience in DeafBlind accessibility, audio description, and wayfinding. 

Together, their backgrounds provided expertise in AD conventions and practices as well as direct access to the visual content when evaluating description quality. Table~\ref{tab:rater-demographics} summarizes the characteristics of the three consultant groups.

\begin{table*}[h]
\centering

\caption{Characteristics of the human rater groups.}
\Description{A five-column table summarizing the three human rater groups. Columns give the group name, number of raters, mean age with range in parentheses, the split of women to men, and the screen readers used, with counts in parentheses. The rows are blind audiences with 15 raters, blind QC specialists with 4, and sighted accessibility experts with 4. Screen reader counts exceed the group sizes because raters reported using more than one, and the entry is blank for the sighted group.}
\label{tab:rater-demographics}
\renewcommand{\arraystretch}{1.15}
\setlength{\tabcolsep}{4pt}

\begin{tabular}{@{}p{0.26\linewidth}cccp{0.3\linewidth}@{}}
\toprule
\textbf{Rater group} & \textbf{N} & \textbf{Age} & \textbf{W/M} & \textbf{Screen readers} \\
\midrule
Blind audiences & 15 & 41.1 (24--57) & 4/11 & JAWS (9), NVDA (8), VoiceOver (1) \\
Blind QC specialists & 4 & 42.0 (37--48) & 3/1 & JAWS (4), NVDA (1), VoiceOver (1) \\
Sighted accessibility experts & 4 & 54.0 (36--71) & 3/1 & -- \\
\bottomrule
\end{tabular}

\end{table*}

\subsubsection{Procedure}

All consultants accessed RateAD through a study-specific website and signed in using their email address. On their first visit, RateAD opened the \textbf{Instructions} page (Appendix~\ref{app:instructions}), which explained the evaluation task and review workflow, defined each issue category with examples, and described the interface features and navigation controls. Reviewers then proceeded to the \textbf{Rating Queue} (Appendix~\ref{app:queue}), which contained the 10 study videos. Video order was randomized for each reviewer, and they were instructed to complete the videos in the order shown. Selecting a video opened the review interface described in Figure~\ref{fig:interface}.

Before beginning the study videos, consultants could optionally review a practice video to become familiar with playback, navigation, and the flagging workflow. The practice video was separate from the evaluation set, with AD generated using the guideline-informed AI procedure described in Section~\ref{sec:ai-generated ad}. Any flags or ratings submitted for this video were excluded from the analysis.

Consultants who attended an onboarding session over Zoom were introduced to the study by a researcher, guided through the RateAD interface, and given an opportunity to try the flagging workflow with the practice video before completing the evaluation independently. 

\subsection{VLM raters}
We evaluated ten VLMs as AD raters (Table~\ref{tab:vlm-raters}). We selected the models primarily based on Video-MME-v2~\cite{fu2026video}, a benchmark of video understanding that evaluates multimodal information aggregation, temporal understanding, and complex temporal reasoning. We used the leaderboard to identify strong proprietary and open-source model families, using newer variants where available at the time of evaluation. We additionally included Claude Opus~5,
which was not reported on the leaderboard, to include another frontier proprietary VLM. Five models were accessed through vendor APIs, while five open-source models were served locally with vLLM~\cite{kwon2023vllm} on a NVIDIA H200.

\begin{table}[h]
\centering
\small
\renewcommand{\arraystretch}{1.2}
\caption{Vision--language models used as AD raters.}
\Description{A four-column table listing the ten vision-language models used as AD raters, with columns for model name, developer, access type, and parameter count. The five proprietary models accessed through vendor APIs appear first, with no parameter count given, followed by a horizontal rule and the five open-source models served locally, with parameter counts ranging from 7 billion to 35 billion. Two of the open-source models are mixture-of-experts architectures, noted as having a smaller number of active parameters.}    
\label{tab:vlm-raters}
\begin{tabular}{@{}llll@{}}
\toprule
Model & Developer & Access & Parameters \\
\midrule
Claude Opus 5~\cite{anthropic2026opus5} & Anthropic & Proprietary & -- \\
GPT-5.6~\cite{openai2026gpt56} & OpenAI & Proprietary & -- \\
GPT-5 mini~\cite{openai2025gpt5} & OpenAI & Proprietary & -- \\
Gemini 3.6 Flash~\cite{google2026gemini36flash} & Google & Proprietary & -- \\
Gemini 3.1 Pro~\cite{google2026gemini31pro} & Google & Proprietary & -- \\
\midrule
Gemma 4 31B-it~\cite{gemmateam2026gemma4} & Google & Open-source & 31B \\
Qwen3.5-27B~\cite{qwen35-27b} & Alibaba & Open-source & 27B \\
Qwen3.5-35B-A3B~\cite{qwen35-35b-a3b} & Alibaba & Open-source & 35B (3B active) \\
Kimi-VL-A3B-Instruct~\cite{kimiteam2025kimivl} & Moonshot AI & Open-source & 16B (3B active) \\
MiMo-VL-7B~\cite{yue2025mimo} & Xiaomi & Open-source & 7B \\
\bottomrule
\end{tabular}
\Description{A four-stage horizontal pipeline diagram. Four rounded boxes, each with a numbered badge, colored heading, and icon, run left to right: a green Prompt box, an amber Input box, a blue VLM Raters box, and a red Timestamped Flag box. A plus sign joins the first two boxes, and arrows lead from the second to the third and from the third to the fourth, so prompt and input are combined and then passed through the raters to produce flags.
Box 1, Prompt, marked with a document icon, lists the reviewer role given to the model, quoted as You are a professional AD quality-control reviewer, followed by five numbered issue categories with definitions: Over-described, Under-described, Timing conflict, Not factual, and Mismatched tone, and a final item for professional AD standards.
Box 2, Input, marked with film strip, timestamped image, and document icons, specifies that video is segmented into 30-second units and that frames are extracted at 2 frames per second, yielding 60 timestamped frames per segment. It also lists two kinds of video context: all AD clips with start and end timestamps, which reveals intervals containing no AD, and the full-video dialogue transcript with dialogue text and timestamps.
Box 3, VLM Raters, marked with an icon of stacked cubes, states that ten VLMs were used, five proprietary models accessed through APIs and five open-source models served locally with vLLM on an NVIDIA H200. It notes a standardized configuration covering prompt, input, frame sampling, rating rules, and output schema, and that one request was issued per 30-second segment across the ten videos.
Box 4, Timestamped Flag, marked with a red flag positioned on a timeline, lists what each model returns: an issue timestamp and category drawn from the five issue types, the AD clip where the issue occurs when applicable, supporting evidence and rationale, and no flag when no problem is identified.}
\end{table}

\begin{figure*}[h]
    \centering
    \includegraphics[width=0.95\textwidth]{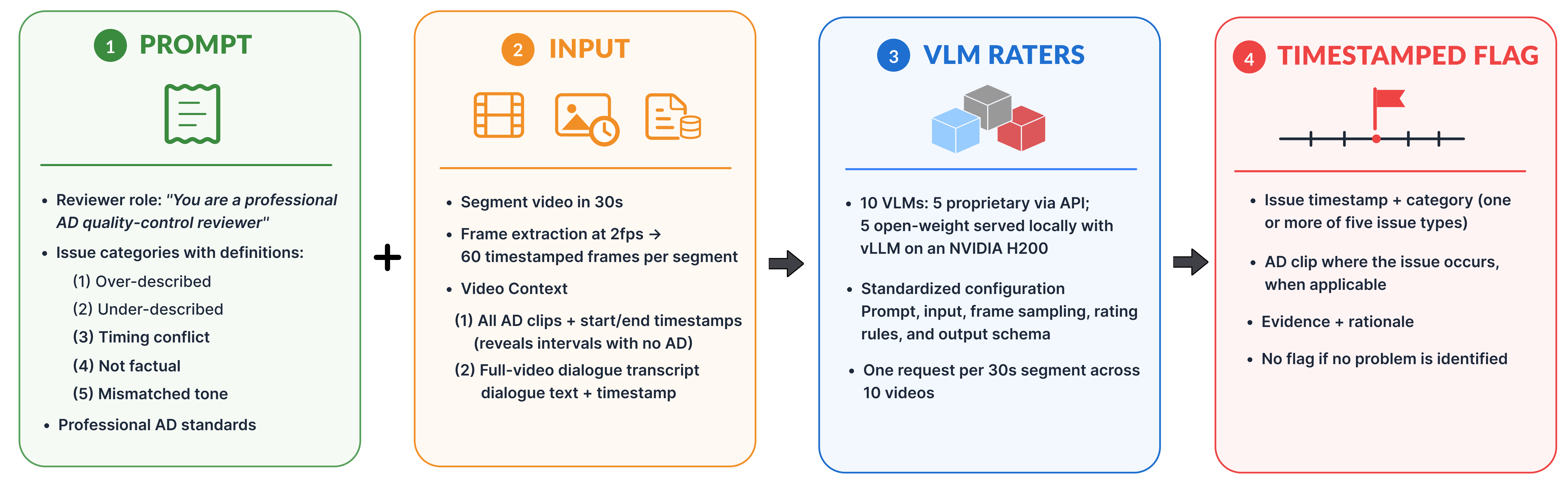}
    \caption{VLM-based AD quality evaluation workflow. Each VLM received a shared prompt defining the reviewer role, five AD issue categories, and professional AD principles. Videos were divided into 30\,s segments and represented by timestamped frames together with the complete AD track and dialogue transcript for video-level context. Ten VLMs evaluated each segment under a standardized configuration and returned timestamped issue flags with the associated AD clip, supporting evidence, and rationale.}
    \label{fig:vlm-rating-workflow}
\end{figure*}

All models were evaluated under the same configuration, including the system prompt, video segmentation, frame sampling, timestamp labels, and output schema. Figure~\ref{fig:vlm-rating-workflow} summarizes the shared rating procedure.

The system prompt assigned the model a persona (\textit{``You are a professional AD quality-control reviewer''}), instructed it to identify specific problems, and provided a list of AD best practices drawn from established conventions \cite{2024DescribedDCMP, NationalCenterforAccessibleMedia2017AccessibleGuidelines, YouDescribeYouDescribe.Https://www.youdescribe.org/}. We included the five issue categories defined in RateAD including the same definition presented to human raters: Over-described, Under-described, Timing Conflict, Not Factual, and Mismatched Tone. The Technical Issue category was excluded because the models neither received the rendered audio track nor interacted with the RateAD interface. Figure \ref{fig:vlm-prompt} shows an excerpt of the prompt. The complete prompt appears in Appendix~\ref{app:prompt}.

\begin{figure}[h]
\footnotesize
\textbf{Excerpt of the VLM rating prompt}
\label{fig:vlm-prompt}
\begin{lstlisting}[style=prompt]
You are a professional audio description (AD) quality-control reviewer. Identify specific problems in the AD using professional description principles.

## AD BEST PRACTICES
* Describe what is visually important, clearly and concisely.
* Be factual; avoid unsupported interpretation or editorializing.
* Do not repeat information already clear from dialogue or already established in the AD.
(*@[\ldots further principles]@*)

## WHAT TO FLAG
Only use these categories: over_described,
under_described, timing_conflict, not_factual, mismatched_tone. Each is defined with flagging criteria, e.g.:

### over_described
The description says more than the moment needs. It may be too wordy, explain something obvious, or describe sounds or dialogue the audience can already hear.
(*@[\ldots definitions of the other four categories]@*)

Use the full dialogue and AD track for context, but flag only problems in the current segment.

## OUTPUT
For each issue, provide: timestamp, issue
category, clip_index, evidence, rationale.
If there are no meaningful problems, return
no flags.
\end{lstlisting}

\caption{Excerpt of the VLM rating prompt. The complete prompt, including category definitions and detailed timing instructions, appears in Appendix~\ref{app:prompt}}
\Description{A code listing showing an excerpt of the prompt given to the VLM raters, formatted with Markdown-style section headers. It opens by assigning the reviewer role, then moves through three sections: AD BEST PRACTICES, listing three of sixteen description principles; WHAT TO FLAG, naming the five permitted issue categories and giving the over_described definition as an example; and OUTPUT, specifying the fields required for each reported issue. Bracketed ellipses mark the omitted principles and category definitions, which appear in full in Appendix C.}
\label{fig:vlm-prompt}
\end{figure}

Each video was divided into uniform 30\,s segments covering its full runtime, including intervals without AD. Each request contained the full-video AD track and dialogue transcript for context, a chronological timeline of the current segment, and frames sampled at 2 frame per second (fps) with explicit timestamp labels. Responses were constrained to a JSON schema specifying, for each identified problem, the timestamp, issue category, affected AD clip index (or \texttt{null} for missing description), supporting evidence, and rationale; an empty list indicated no problems were found.

\subsection{Data Analysis}

Participants' flags were classified into six issue categories: Over-described, Under-described, Timing Conflict, Not Factual, Mismatched Tone, and Technical Issues. Two researchers independently reviewed all flags and accompanying notes. Flags marked Other were assigned to the applicable existing categories based on the participants' descriptions, which fit within the six categories. The researchers also checked whether the selected categories matched the accompanying notes and corrected occasional inconsistencies. For example, a note describing overlap with music was classified as a Timing Conflict even when the participant had selected Technical Issues or Mismatched Tone. The researchers compared their classifications and resolved disagreements through discussion to produce the final adjudicated dataset. After adjudication, the corpus contained 1,283 flags across 1,133 annotated moments, together with comprehension and enjoyment ratings for every video. 

Each retained issue was counted separately, so a record containing two issues (e.g., Not Factual and Timing Conflict) contributed two flags. Technical Issues accounted for 3.6\% of adjudicated flags across the 23 participants and 10 videos. This category was available only to human raters because it primarily captured interface, text-to-speech, and playback problems rather than issues in the AD content itself; VLM raters evaluated only the five AD-quality categories.

\input{sections/section6}

\input{sections/section7}

\input{sections/new-discussion}

\section{Limitations}
Our study has two main limitations. First, the evaluation included 23 raters and ten short videos. Although we found consistent evidence across agreement, overall ratings, and quality rankings, a larger sample is needed to more fully validate RateAD as an evaluation instrument and test the stability of these findings across viewers, content types, and AD sources. Second, the VLMs did not experience the rendered AD audio and therefore could not assess aspects such as audio mixing, audibility, pronunciation, or vocal delivery, which matter to BLV audiences~\cite{clavero2019opera}. We also standardized all AD with a single TTS voice, including descriptions originally recorded by trained describers, which removed differences in vocal performance. Future work should incorporate these audio-level qualities into RateAD alongside evaluation of the description content itself.

\section{Conclusion}
We presented RateAD, a structured review instrument that records where AD problems occur and how they are characterized, extending professional QC practices to AD produced outside professional settings. Across 23 human raters, flag-count rankings were consistent within and across groups, correlated with comprehension and enjoyment, and ranked trained-describer and human-revised AD above minimal-prompt AI output, providing initial evidence for RateAD as an evaluation instrument. Applied to ten VLMs, the same structure showed that leading models can approximate human quality rankings, while inspection of individual flags revealed both issues that humans missed and model objections that were themselves incorrect. By keeping each judgment tied to a specific moment, RateAD makes VLM output inspectable and supports its use as candidate concerns for subsequent human review.

\bibliographystyle{ACM-Reference-Format}
\bibliography{reference}

\include{appendix/app}

\end{document}

%% file: sections/section6.tex
\section{RateAD Evaluation with Human Raters}

\subsection{Flagging patterns across human raters}
\label{sec:flagging-patterns}

\begin{figure*}[h]
\centering
\includegraphics[width=0.75\linewidth]{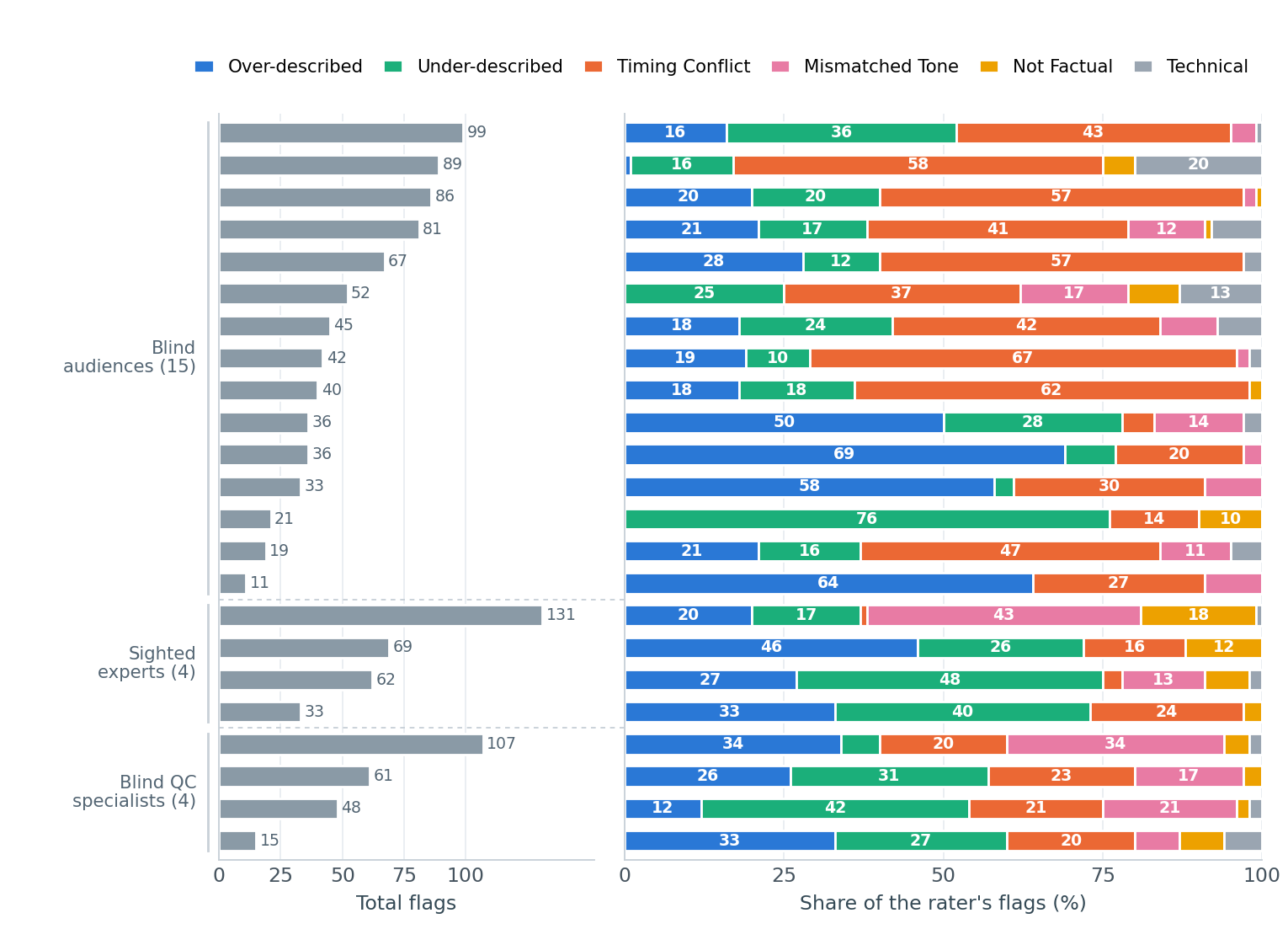}
\caption{Flagging patterns across human raters. Left: total number of flags submitted by each rater across the ten videos. Right: distribution of each rater's flags across issue categories, shown as a percentage of that rater's total flags. Raters are grouped as blind audience members, sighted accessibility experts, and blind QC specialists.}
\Description{A pair of horizontal bar charts sharing one vertical axis, with one row per human rater. The 23 raters are stacked in three labeled groups, ordered from most to fewest flags within each group: blind audiences with 15 raters, sighted experts with 4, and blind QC specialists with 4. Dashed lines separate the groups.
The left chart, titled Total flags, shows each rater's total flag count as a single grey bar on an axis running from 0 to just over 125, with each bar labeled by value. Blind audience totals fall from 99 down to 11; sighted expert totals are 131, 69, 62, and 33; blind QC specialist totals are 107, 61, 48, and 15. The highest single total belongs to a sighted expert and the second highest to a blind QC specialist, but every group contains both high and low flaggers, and the three ranges overlap substantially.
The right chart, titled Share of the rater's flags in percent, shows the same raters as 100 percent stacked bars divided into six color-coded issue categories: Over-described in blue, Under-described in green, Timing Conflict in orange, Mismatched Tone in pink, Not Factual in yellow, and Technical in grey. Percentages are printed inside the larger segments. The composition varies widely from rater to rater rather than by group: some raters are dominated by a single category, with individual bars reaching 76 percent Under-described, 69 and 64 percent Over-described, and 67 and 62 percent Timing Conflict, while others spread their flags across four or more categories. Mismatched Tone is visibly larger for several blind QC specialists and one sighted expert than for most blind audience raters. Not Factual and Technical occupy only thin slivers in most bars.}
\label{fig:flag-rater}
\end{figure*}

Figure~\ref{fig:flag-rater} shows the number and composition of flags submitted by each rater. Flagging frequency varied substantially across individuals. Blind audience raters submitted a mean of 50.5 flags across the ten videos ($SD=27.6$, range $=11$--$99$), sighted accessibility experts a mean of 73.8 ($SD=41.2$, range $=33$--$131$), and blind QC specialists a mean of 57.8 ($SD=38.1$, range $=15$--$107$). The broad and overlapping ranges indicate substantial variation within each rater group as well as differences in average flagging frequency across groups.

Raters also differed in the types of issues they flagged. Although all groups used multiple categories, the distribution of categories varied considerably across individuals. Mismatched Tone, for example, was particularly prominent for several blind QC specialists and one sighted accessibility expert, but less prominent for most blind audience raters.

Such differences are consistent with the evaluator effect observed in prior evaluation research, in which evaluators applying the same method identify different sets of problems~\cite{hertzum2001evaluator}. Prior work further suggests that evaluator expertise and domain knowledge can affect both the number and types of problems identified~\cite{nielsen1992finding,folstad2010usability}. Thus, differences in flagging frequency or category use do not necessarily imply that raters reached different overall assessments of the videos.

\subsection{Rater Agreement}
\label{sec:agreement}

Because flagging frequency varied across raters, we assess agreement based on the relative ordering of the ten videos within each rater rather than on absolute flag counts. We use Kendall's coefficient of concordance $W$~\cite{kendall1939rankings}, where 0 indicates no agreement and 1 indicates identical rankings. Significance was assessed using a $\chi^2$ test. We report agreement across all 23 raters and separately for each rater group.

\subsubsection{Agreement in Flag-Count Rankings}

\begin{figure*}[h]
\centering
\includegraphics[width=0.75\linewidth]{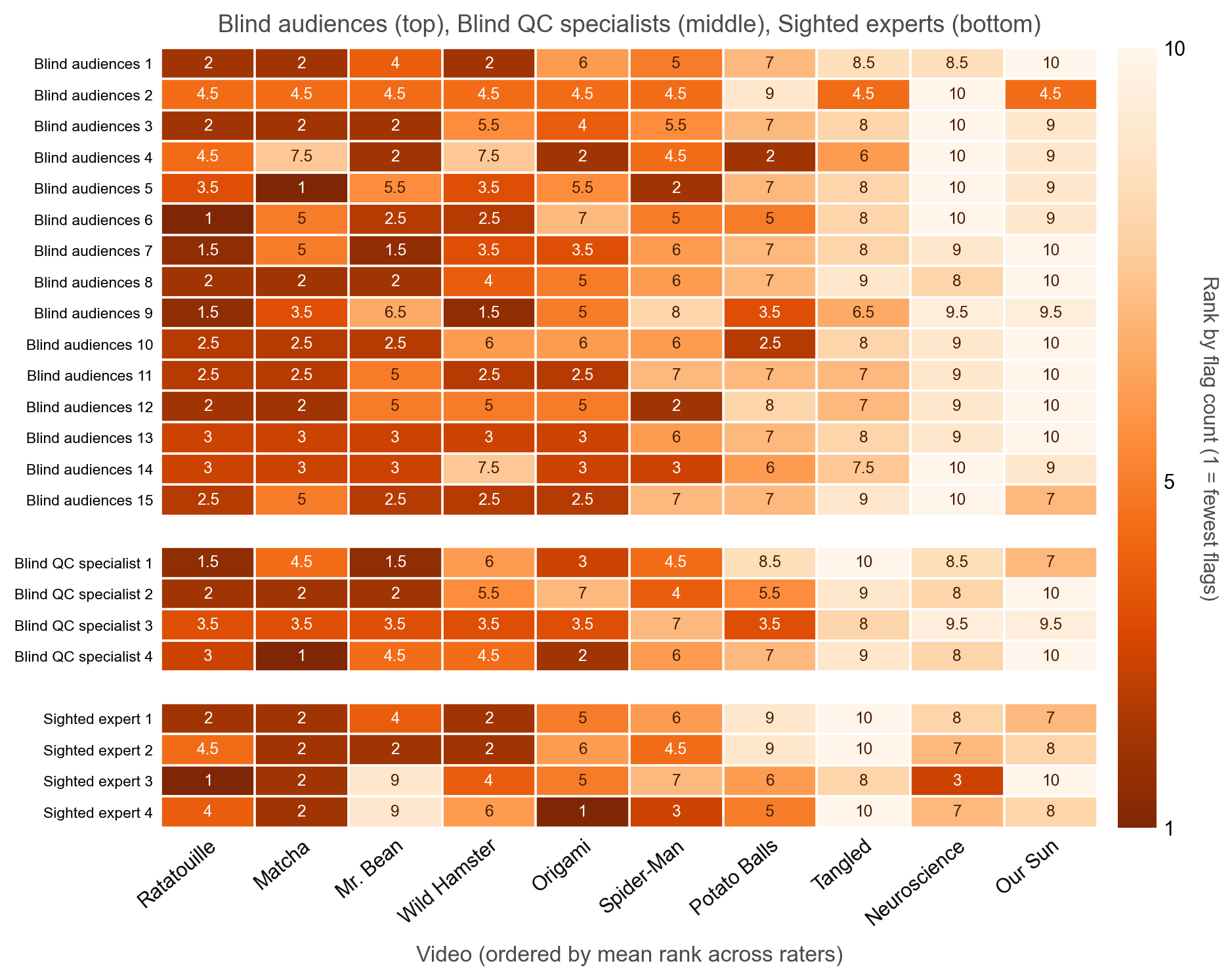}
\caption{Within-rater rankings of the ten videos based on total flag count. For each rater, rank 1 indicates the video with the fewest flags and rank 10 the video with the most flags; ties are assigned the average of the tied rank positions. Videos are ordered by mean rank across all human raters.}
\Description{A heatmap of rank values with 23 rows, one per human rater, and 10 columns, one per video. Rows are stacked in three labeled groups separated by gaps, as noted in the title above the plot: blind audiences 1 through 15 at the top, blind QC specialists 1 through 4 in the middle, and sighted experts 1 through 4 at the bottom. Columns are the ten videos ordered by mean rank across raters, from left to right: Ratatouille, Matcha, Mr. Bean, Wild Hamster, Origami, Spider-Man, Potato Balls, Tangled, Neuroscience, and Our Sun.
Each cell holds that rater's rank for that video and is shaded on a sequential orange-brown scale keyed to the color bar at the right, labeled rank by flag count where 1 is fewest flags. Dark brown marks rank 1 and pale cream marks rank 10. Half-values such as 1.5, 2.5, 4.5 and 9.5 appear throughout, reflecting midranks assigned where a rater gave two or more videos the same flag count.
The dominant visual pattern is a left-to-right gradient from dark to light that holds across nearly every row. The five leftmost videos are consistently dark, with most raters assigning ranks between 1 and 6, while the three rightmost videos, Tangled, Neuroscience and Our Sun, are consistently pale, with most raters assigning ranks of 8, 9 or 10. Individual rows depart from the trend in places, and a few raters invert particular columns, most visibly sighted expert 3, who ranks Neuroscience 3 where most raters place it near 9 or 10, and sighted expert 4, who ranks Origami 1. The gradient is present in all three rater groups.}
\label{fig:rater-heatmap}
\end{figure*}

For each rater, we ranked the ten videos from 1 (fewest flags) to 10 (most flags). When two or more videos had the same flag count, they were assigned the average of the rank positions they occupied (midranks). Figure~\ref{fig:rater-heatmap} shows these within-rater rankings, with videos ordered by their mean rank across raters. Despite differences in individual rankings, the figure shows a broadly consistent ordering: videos toward the low-flag end tend to receive lower ranks across raters, while those toward the high-flag end tend to receive higher ranks.

We quantified this consistency using Kendall's $W$ (Table~\ref{tab:w-flags}). Across all 23 raters, agreement in rankings based on total flag count was $W=.662$ ($p<.0001$). Although the videos were relatively similar in length (Section~\ref{sec:videos}), we also ranked them using flag counts normalized by video duration to account for remaining differences in length. Agreement was nearly unchanged ($W=.647$, $p<.0001$), indicating that normalization had little effect on concordance.

\begin{table*}[h]
\centering
\renewcommand{\arraystretch}{1.2}
\caption{Kendall's $W$ for rankings of the ten videos under two flag-count scalings, with the group mean of each measure per rater. Total flags is a rater's flag count summed across the ten videos; flags per minute divides that total by the 22.3 minutes of video.}
\Description{A table of Kendall's coefficient of concordance for rankings of the ten videos, reported under two scalings of flag count. After columns for the rater group and its size, two blocks of three columns give the group mean, W, and p-value, first for total flag count and then for flags per minute. Rows cover blind audiences, blind QC specialists, sighted experts, and all raters combined. Every W is significant, and the two scalings give nearly identical values, indicating that normalizing by video duration changes little.}
\label{tab:w-flags}
\begin{tabular}{@{}lc rrr rrr@{}}
\toprule
& & \multicolumn{3}{c}{Total flag count} & \multicolumn{3}{c}{Flags per minute} \\
\cmidrule(lr){3-5} \cmidrule(lr){6-8}
Group & No. of raters & $M$ & $W$ & $p$ & $M$ & $W$ & $p$ \\
\midrule
Blind audiences      & 15 & 50.5 & .711 & $<$.0001* & 2.26 & .681 & $<$.0001* \\
Blind QC specialists &  4 & 57.8 & .797 & .0007*    & 2.59 & .781 & .0009* \\
Sighted accessibility experts      &  4 & 73.8 & .642 & .0059*    & 3.30 & .626 & .0074* \\
\addlinespace
All raters           & 23 & 55.8 & .662 & $<$.0001* & 2.50 & .647 & $<$.0001* \\
\bottomrule
\multicolumn{8}{@{}l@{}}{\footnotesize *~$p < 0.05$. A significant $W$ indicates that raters' rankings agree beyond chance.} \\
\end{tabular}
\end{table*}

Agreement was also significant within each rater group. Blind QC specialists showed the highest concordance based on total flag count ($W=.797$), followed by blind audiences ($W=.711$) and accessibility experts ($W=.642$). The same ordering across groups was observed after normalizing flag counts by video duration.

\subsubsection{Agreement in Rating-Based Rankings}

Raters also showed significant agreement in their rankings based on comprehension and enjoyment (Table~\ref{tab:w-ratings}). Across all 23 raters, concordance was $W=.585$ for comprehension, $W=.521$ for enjoyment, and $W=.625$ for the average of the two ratings. Comprehension produced higher concordance than enjoyment within each rater group. Averaging the two ratings produced the highest concordance for the blind audience and blind QC groups, while agreement among accessibility experts was nearly identical to that for comprehension alone. Blind QC specialists again showed the highest concordance across all three rating measures, followed by accessibility experts and blind audiences.

\begin{table*}[h]
\centering
\renewcommand{\arraystretch}{1.2}
\caption{Kendall's $W$ for rankings of the ten videos by comprehension, enjoyment, and their average.}
\Description{A table of Kendall's coefficient of concordance for rankings of the ten videos by subjective rating rather than flag count. After columns for the rater group and its size, three blocks of two columns give W and its p-value for comprehension, enjoyment, and the average of the two. Rows cover blind audiences, blind QC specialists, accessibility experts, and all raters combined. Every value is significant, comprehension exceeds enjoyment in every group, and the averaged measure is highest in most.}
\label{tab:w-ratings}
\begin{tabular}{@{}lc rr rr rr@{}}
\toprule
& & \multicolumn{2}{c}{Comprehension} & \multicolumn{2}{c}{Enjoyment} & \multicolumn{2}{c}{Average} \\
\cmidrule(lr){3-4} \cmidrule(lr){5-6} \cmidrule(lr){7-8}
Group & No. of raters & $W$ & $p$ & $W$ & $p$ & $W$ & $p$ \\
\midrule
Blind audiences       & 15 & .568 & $<$.0001* & .506 & $<$.0001* & .614 & $<$.0001* \\
Blind QC specialists  &  4 & .737 & .002*     & .690 & .003*     & .757 & .001* \\
Sighted accessibility experts &  4 & .688 & .003*     & .604 & .010*     & .687 & .003* \\
\addlinespace
All raters            & 23 & .585 & $<$.0001* & .521 & $<$.0001* & .625 & $<$.0001* \\
\bottomrule
\multicolumn{8}{@{}l@{}}{\footnotesize *~$p < 0.05$. A significant $W$ indicates that raters' rankings agree beyond chance.} \\
\end{tabular}
\end{table*}

\subsection{Relationships Between Flag Counts, Comprehension, and Enjoyment}
\label{sec:flag-rating-correlation}

The ten video-level mean flag counts were right-skewed and departed from normality (Shapiro--Wilk $W=.803$, $p=.016$)~\cite{shapiro1965analysis}. Following recommendations to use rank-based correlation for nonnormally distributed data~\cite{schober2018correlation}, we use Spearman's correlation for the analyses below.

Comprehension and enjoyment were strongly positively correlated across the ten videos, both across all raters and within each rater group (Table~\ref{tab:comp-enjoy-correlations}; $r_s=.845$--$.982$, all $p\leq.004$). This alignment supports using their average as a summary of the two ratings.

\begin{table*}[h]
\centering
\renewcommand{\arraystretch}{1.2}
\caption{Spearman correlations between mean comprehension and mean enjoyment across the ten videos. Exact two-sided permutation $p$-values are unadjusted for multiple comparisons.}
\Description{A four-column table of Spearman correlations between mean comprehension and mean enjoyment across the ten videos, with columns for the rater group, its size, the correlation coefficient, and the p-value from an exact two-sided permutation test. Rows cover blind audiences, blind QC specialists, sighted accessibility experts, and all raters combined. All four correlations are strong, positive, and significant.}
\label{tab:comp-enjoy-correlations}
\begin{threeparttable}
\begin{tabular}{@{}l c r r@{}}
\toprule
Group & No. of raters & $r_s$ & $p$ \\
\midrule
Blind audiences              & 15 & .964 & $<$.001* \\
Blind QC specialists         &  4 & .845 & .004* \\
Sighted accessibility experts &  4 & .972 & $<$.001* \\
\addlinespace
All raters                   & 23 & .982 & $<$.001* \\
\bottomrule
\end{tabular}
\begin{tablenotes}\footnotesize
\item *~$p < 0.05$. A significant $r_s$ indicates a non-zero comprehension--enjoyment correlation beyond chance.
\end{tablenotes}
\end{threeparttable}
\end{table*}

We then tested whether videos receiving more flags also received lower ratings. As shown in Table~\ref{tab:flag-rating-correlation}, mean flag counts were negatively correlated with comprehension ($r_s=-.742$, $p=.014$), enjoyment ($r_s=-.796$, $p=.006$), and their average ($r_s=-.745$, $p=.013$) across all raters, all corresponding to large associations~\cite{ellis2010essential}. The same negative pattern appeared within each rater group, with the strongest associations among blind audience raters. Correlations among accessibility experts were more moderate and did not reach statistical significance.

\begin{table*}[h]
\centering
\renewcommand{\arraystretch}{1.2}
\caption{Spearman correlations ($r_s$) between video-level mean flag counts and mean ratings across the ten videos.}
\Description{A table of Spearman correlations between video-level mean flag counts and mean ratings across the ten videos. After columns for the rater group and its size, three blocks of two columns give the correlation coefficient and p-value for comprehension, enjoyment, and the average of the two. Rows cover blind audiences, blind QC specialists, accessibility experts, and all raters combined. Every coefficient is negative, meaning videos with more flags received lower ratings. The associations are strongest for blind audiences and weakest for accessibility experts, whose three correlations are the only ones that do not reach significance.}
\label{tab:flag-rating-correlation}
\begin{tabular}{@{}lc rr rr rr@{}}
\toprule
& & \multicolumn{2}{c}{Comprehension} &
\multicolumn{2}{c}{Enjoyment} &
\multicolumn{2}{c}{Average} \\
\cmidrule(lr){3-4} \cmidrule(lr){5-6} \cmidrule(lr){7-8}
Group & No. of raters & $r_s$ & $p$ & $r_s$ & $p$ & $r_s$ & $p$ \\
\midrule
Blind audiences       & 15 & $-$.782 & .008* & $-$.867 & .001* & $-$.842 & .002* \\
Blind QC specialists  &  4 & $-$.665 & .036* & $-$.691 & .027* & $-$.624 & .054 \\
Sighted accessibility experts &  4 & $-$.412 & .236  & $-$.523 & .121  & $-$.477 & .163 \\
\addlinespace
All raters            & 23 & $-$.742 & .014* & $-$.796 & .006* & $-$.745 & .013* \\
\bottomrule
\multicolumn{8}{@{}l@{}}{\footnotesize *~$p < 0.05$. A significant $r_s$ indicates a non-zero flag--rating correlation beyond chance.} \\
\end{tabular}
\end{table*}

\subsection{Consistency of Quality Rankings Across Measures}
\label{sec:quality-rankings}

Finally, we assessed whether rankings based on flag counts, comprehension, and enjoyment aligned with expected differences across AD production sources. The ten videos were ranked on each measure, with lower ranks indicating fewer flags or higher ratings. We then averaged the three ranks to obtain a mean rank score for each video (Table~\ref{tab:quality-rankings}).

\begin{table*}[h]
\centering
\renewcommand{\arraystretch}{1.15}
\caption{Ranking of the ten videos based on mean flag count, comprehension, and enjoyment. Lower mean rank scores indicate better outcomes across the three measures.}
\label{tab:quality-rankings}
\begin{tabular}{@{}ll rrr rrrr@{}}
\toprule
& & \multicolumn{3}{c}{Mean scores} & \multicolumn{4}{c}{Ranks} \\
\cmidrule(lr){3-5} \cmidrule(l){6-9}
Video & AD source & Flags & Comp. & Enjoy. & Flags & Comp. & Enjoy. & Mean rank \\
\midrule
\textit{Wild Hamster} & Guideline-informed + context AI + HITL & 1.78 & 4.96 & 4.65 & 3 & 1 & 1 & 1.67 \\
\textit{Ratatouille} & Trained-describer AD & 0.78 & 4.87 & 4.39 & 2 & 2 & 2.5 & 2.17 \\
\textit{Matcha Latte} & Guideline-informed + context AI + HITL & 0.70 & 4.61 & 4.04 & 1 & 4 & 4 & 3.00 \\
\textit{Mr. Bean} & Trained-describer AD & 2.13 & 4.78 & 4.39 & 5 & 3 & 2.5 & 3.50 \\
\textit{Spider-Man} & Guideline-informed + context AI & 2.43 & 4.17 & 3.70 & 6 & 5.5 & 5 & 5.50 \\
\textit{Potato Balls} & Minimal-prompt AI & 5.39 & 4.17 & 3.57 & 7 & 5.5 & 6 & 6.17 \\
\textit{Origami Fish} & Guideline-informed + context AI & 2.00 & 3.35 & 3.17 & 4 & 8 & 7 & 6.33 \\
\textit{Our Sun} & Minimal-prompt AI & 15.35 & 3.83 & 2.87 & 10 & 7 & 8 & 8.33 \\
\textit{Tangled} & Minimal-prompt AI & 10.04 & 2.91 & 2.48 & 8 & 9 & 9 & 8.67 \\
\textit{The Neuron} & Minimal-prompt AI & 13.17 & 2.43 & 2.13 & 9 & 10 & 10 & 9.67 \\
\bottomrule
\end{tabular}
\end{table*}

The resulting ordering largely followed the expected pattern across AD sources. The two trained-describer videos and the two AI-generated videos with human revision occupied the four highest positions, while three of the four minimal-prompt AI videos occupied the three lowest positions. The two guideline-informed + context AI videos fell between these groups. One exception was \textit{Potato Balls}, a minimal-prompt AI video, which ranked slightly above \textit{Origami Fish}, a guideline-informed + context AI video.

The rankings were also broadly consistent across the three individual measures. Videos receiving fewer flags generally also received higher comprehension and enjoyment ratings, although individual videos shifted several positions depending on the measure. This overall alignment provides evidence of convergent validity, while the placement of the trained-describer and human-revised videos near the top of the ordering is consistent with known-groups validity.

\FloatBarrier

%% file: sections/section7.tex
\section{RateAD Evaluation with VLM Raters}

\subsection{Flagging patterns across VLM raters}
\label{sec:vlm-flagging-patterns}

\begin{figure*}[h]
\centering
\includegraphics[trim={2.5cm 1cm 0cm 0cm}, width=0.75\linewidth]{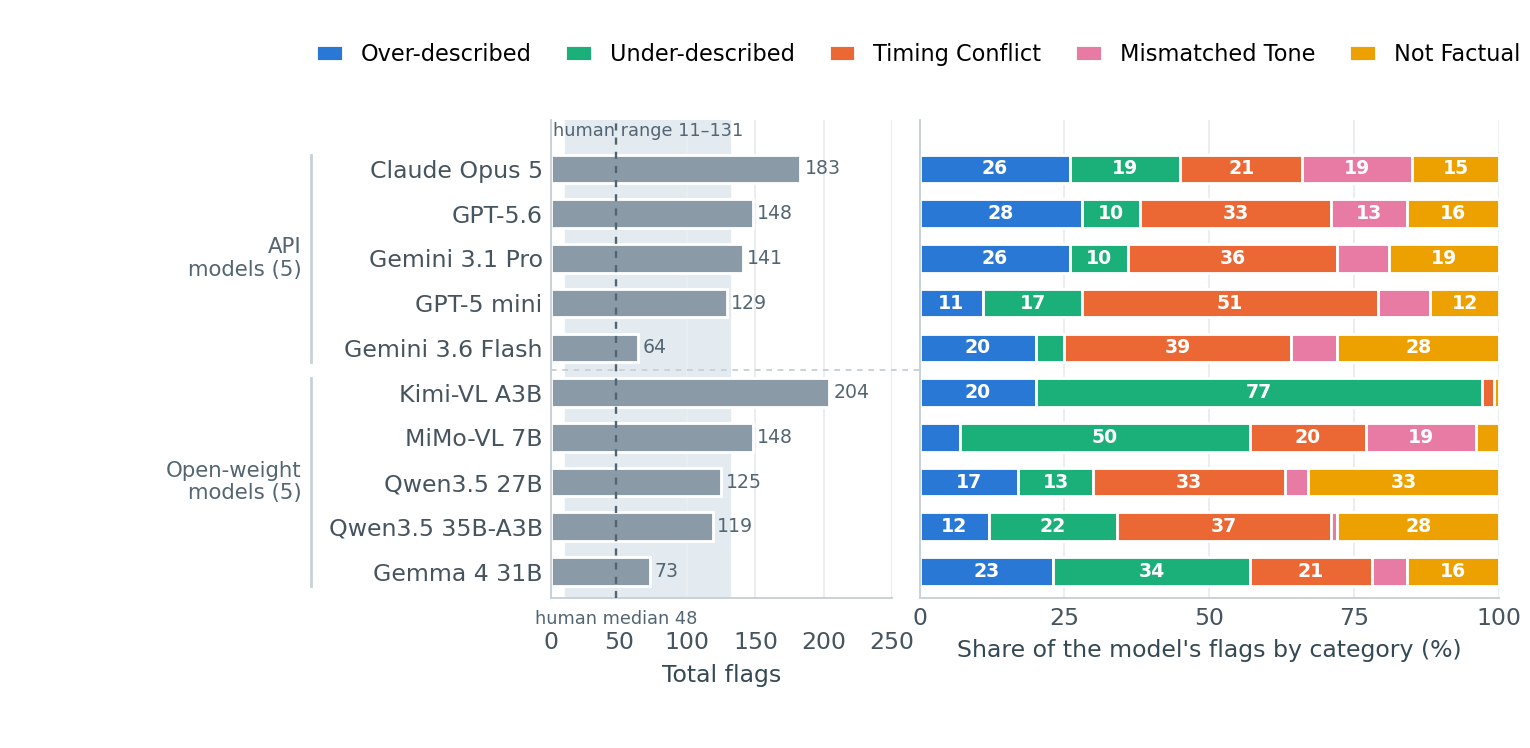}
\caption{Flagging patterns across VLM raters. Left: total flags across the ten videos, with the human median (dashed line) and observed range (shaded region) shown for reference. Right: percentage of each model's flags assigned to the five issue categories. Models are grouped as proprietary and open-weight.}
\Description{A pair of horizontal bar charts sharing one vertical axis, with one row per VLM. The ten models are stacked in two labeled groups of five: API models at the top and open-weight models at the bottom, separated by a dashed line, each group ordered from most to fewest flags.
The left chart, titled Total flags, shows each model's total as a grey bar on an axis running from 0 to 250, with each bar labeled by value. A vertical dashed line marks the human median of 48, and a shaded band marks the observed human range of 11 to 131. Among the API models, Claude Opus 5 recorded 183, GPT-5.6 148, Gemini 3.1 Pro 141, GPT-5 mini 129, and Gemini 3.6 Flash 64. Among the open-weight models, Kimi-VL A3B recorded 204, MiMo-VL 7B 148, Qwen3.5 27B 125, Qwen3.5 35B-A3B 119, and Gemma 4 31B 73. Every model's bar extends past the human median line, and five bars, drawn from both groups, extend past the upper edge of the shaded human range.
The right chart, titled Share of the model's flags by category in percent, shows the same models as 100 percent stacked bars divided into five color-coded categories: Over-described in blue, Under-described in green, Timing Conflict in orange, Mismatched Tone in pink, and Not Factual in yellow. Technical does not appear, as it was available only to human raters. Percentages are printed inside the larger segments. Among the API models, Timing Conflict forms the largest segment for GPT-5.6, Gemini 3.1 Pro, GPT-5 mini and Gemini 3.6 Flash, reaching 51 percent for GPT-5 mini, while Claude Opus 5 is the most evenly divided model in the chart, with no category above 26 percent. Among the open-weight models the distributions are more lopsided: Under-described dominates Kimi-VL A3B at 77 percent and MiMo-VL 7B at 50 percent, while Qwen3.5 27B splits its flags between Timing Conflict and Not Factual at 33 percent each. Mismatched Tone is a thin sliver for most models.}
\label{fig:flag-pattern-by-model}
\end{figure*}

Figure~\ref{fig:flag-pattern-by-model} summarizes differences across VLM raters in total flag volume and category distribution. VLMs generally produced more flags than individual human raters. Across the ten videos, model totals ranged from 64 to 204 flags, compared with 11 to 131 among the 23 human raters (median 48). All ten models exceeded the human median, and five produced more flags than the most frequent human flagger. The difference was not limited to one model family, although flagging frequency also varied considerably across models.

The models also differed in the types of problems they identified. Among the proprietary models, Timing Conflict accounted for the largest share of flags for several models, but the relative use of the other categories varied. Differences were more pronounced among the open-weight models. For example, Under-described accounted for 80\% of Kimi-VL-A3B's flags and 50\% of MiMo-VL-7B's, whereas Qwen3.5-27B assigned a substantially larger share to Not Factual. 

Variation in category use was not unique to the VLM raters. As reported in Section~\ref{sec:flagging-patterns}, the human rater groups also differed in their category distributions, particularly for Timing Conflict and Mismatched Tone. However, the VLM distributions showed additional departures from the pooled human pattern. The proprietary models were broadly similar to humans on several categories but placed relatively greater emphasis on Not Factual and less on Under-described, whereas the open-weight models were more strongly concentrated on Under-described. These patterns suggest that models differ not only in how often they flag, but also in the kinds of AD problems they preferentially identify. 

\subsection{Rater Agreement}
\label{sec:vlm-agreement}

\begin{figure*}[h]
\centering
\includegraphics[width=0.75\linewidth]{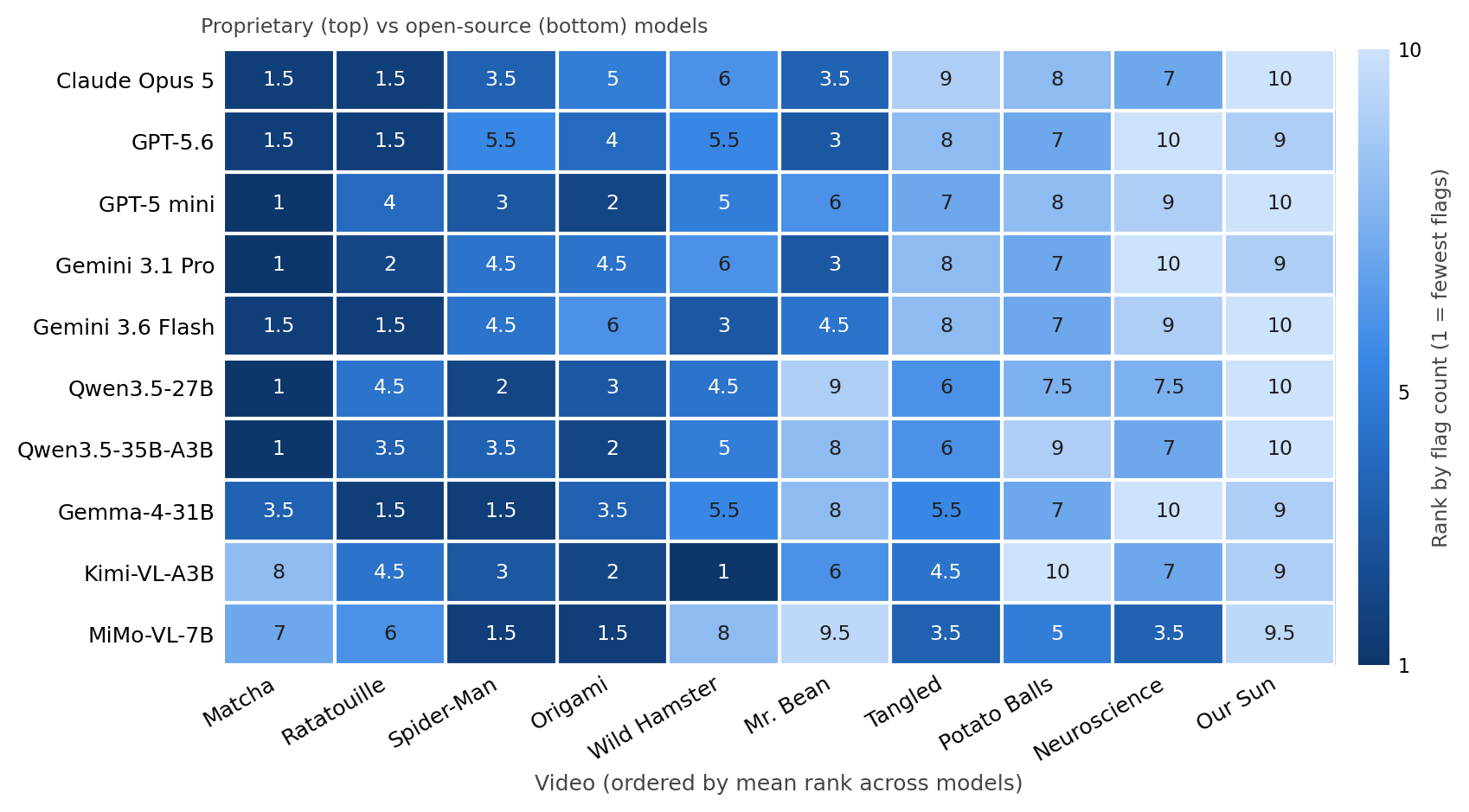}
\caption{Within-model rankings of the ten videos based on flag count. Rank 1 indicates the fewest flags and rank 10 the most. Proprietary models are shown in the top panel and open-weight models in the bottom panel.}
\Description{A heatmap of rank values with 10 rows, one per VLM, and 10 columns, one per video. The five proprietary models occupy the top rows, in order Claude Opus 5, GPT-5.6, GPT-5 mini, Gemini 3.1 Pro and Gemini 3.6 Flash, and the five open-weight models the bottom rows, in order Qwen3.5-27B, Qwen3.5-35B-A3B, Gemma-4-31B, Kimi-VL-A3B and MiMo-VL-7B. Columns are the ten videos ordered by mean rank across models, from left to right: Matcha, Ratatouille, Spider-Man, Origami, Wild Hamster, Mr. Bean, Tangled, Potato Balls, Neuroscience and Our Sun.
Each cell holds that model's rank for that video and is shaded on a sequential blue scale keyed to the color bar at the right, labeled rank by flag count where 1 is fewest flags. Dark navy marks rank 1 and pale blue marks rank 10. Half-values such as 1.5, 3.5, 4.5 and 9.5 appear throughout, reflecting midranks assigned where a model gave two or more videos the same flag count.
The dominant pattern is a left-to-right gradient from dark to light. The five proprietary rows are strikingly uniform: each assigns ranks of 1 through 6 to the six leftmost videos and 7 through 10 to the four rightmost, with Our Sun and Neuroscience consistently ranked 9 or 10. The first three open-weight rows follow the same shape less tightly. The bottom two rows break it: Kimi-VL-A3B ranks Matcha 8 and Potato Balls 10 while placing Wild Hamster at 1, and MiMo-VL-7B ranks the two leftmost videos 7 and 6 and Mr. Bean 9.5, scattering dark and pale cells across the row rather than forming a gradient.}
\label{fig:vlm-rankings}
\end{figure*}

To assess whether the models identified the same videos as relatively more or less problematic, we compared their rankings of the ten videos by flag count. Each model's videos were ranked from 1 (fewest flags) to 10 (most flags), following the same ranking procedure used for the human raters. Figure~\ref{fig:vlm-rankings} shows these rankings. The proprietary models produced closely aligned video orderings, while the open-weight models showed greater variation overall, although the Qwen models followed a broadly similar ordering.

We quantified agreement using Kendall's coefficient of concordance ($W$) and repeated the analysis after normalizing flag counts by video duration (Table~\ref{tab:w-flags-models}).

\begin{table*}[h]
\centering
\renewcommand{\arraystretch}{1.2}
\caption{Kendall's $W$ for VLM rankings of the ten videos based on total flags and flags per minute, with the family mean of each measure per model. Total flags is a model's flag count summed across the ten videos; flags per minute divides that total by the 22.3 minutes of video.}
\Description{A table of Kendall's coefficient of concordance for VLM rankings of the ten videos, structured in parallel with the equivalent table for human raters. After columns for the model group and its size, two blocks of three columns give the group mean, W, and p-value, first for total flags and then for flags per minute. Rows cover proprietary models, open-source models, and all ten models combined. All values are significant. The two groups have nearly identical mean flag counts but differ sharply in concordance, with the proprietary models agreeing far more closely with one another under both scalings.}
\label{tab:w-flags-models}
\begin{tabular}{@{}lc rrr rrr@{}}
\toprule
& & \multicolumn{3}{c}{Total flags} & \multicolumn{3}{c}{Flags per minute} \\
\cmidrule(lr){3-5} \cmidrule(lr){6-8}
Group & No. of models & $M$ & $W$ & $p$ & $M$ & $W$ & $p$ \\
\midrule
Proprietary models &  5 & 133.0 & .900 & $<$.0001* & 5.95 & .844 & $<$.0001* \\
Open-weight models &  5 & 133.8 & .669 & .0004*    & 5.99 & .527 & .0048* \\
\addlinespace
All models         & 10 & 133.4 & .638 & $<$.0001* & 5.97 & .543 & $<$.0001* \\
\bottomrule
\multicolumn{8}{@{}l@{}}{\footnotesize *~$p < 0.05$. A significant $W$ indicates that models' rankings agree beyond chance.} \\
\end{tabular}
\end{table*}

Ranking agreement was highest among the proprietary models ($W=.900$, $p<.0001$) and remained high after normalizing by video duration ($W=.844$, $p<.0001$). Agreement among the open-weight models was lower for both total flags ($W=.669$, $p=.0004$) and flags per minute ($W=.527$, $p=.0048$). Across all ten models, concordance was $W=.638$ for total flags and $W=.543$ for flags per minute (both $p<.0001$).

These results indicate that the proprietary models produced particularly consistent video-level rankings, while agreement across the open-weight models was more variable.

\subsection{Agreement with Human Rankings}
\label{sec:vlm-human-agreement}

We assessed whether individual VLMs ranked the ten videos similarly to the human raters. For each human group, we defined a consensus ranking using the mean agreed flag count per video across raters in that group. The ten videos were then ranked by these mean counts. We also constructed a consensus ranking across all 23 human raters.

For each VLM, we compared its ranking of the ten videos by total flag count with each human consensus ranking using Kendall's rank correlation coefficient $\tau_b$ (Table~\ref{tab:tau-consensus}). We use Kendall's $\tau_b$ because it measures association between two rankings while adjusting for ties in either ranking~\cite{kendall1945treatment}.

\begin{table*}[h]
\centering
\renewcommand{\arraystretch}{1.2}
\caption{Kendall's $\tau_b$ between each VLM's ranking of the ten videos by flag count and the consensus ranking of each human group, defined using the mean flag count per video. The highest value per column is in bold. The bottom row reports mean leave-one-out $\tau_b$ between an individual human rater and the consensus ranking of the remaining raters in that group (range in brackets).}
\Description{A table of Kendall's tau-b between each VLM's ranking of the ten videos and the consensus ranking of each human group. Rows list the ten models, the five proprietary ones first, followed by a final row giving the mean leave-one-out agreement of an individual human rater with the rest of their group, with the range in brackets as a baseline. The four columns are the three human groups, labeled with their sizes, and all 23 humans combined. Asterisks mark significant values and the highest value in each column is bold. All five proprietary models are significant against every group and sit at or above the human baseline, while the open-source models fall below it, decreasing down the rows to MiMo-VL-7B, the only model with negative coefficients.}
\label{tab:tau-consensus}
\begin{tabular}{@{}L{2.4cm} C{2.4cm} C{2.4cm} C{2.4cm} C{2.4cm}@{}}
\toprule
Model & \makecell{Blind QC\\specialists ($n=4$)} & \makecell{Blind\\audiences ($n=15$)} & \makecell{Accessibility\\experts ($n=4$)} & \makecell{All\\humans ($n=23$)} \\
\midrule
Claude Opus 5    & .851* & .750* & .644* & .659* \\
GPT-5.6          & \textbf{.897}* & \textbf{.887}* & .552* & .796* \\
GPT-5 mini       & .629* & .600* & .584* & .689* \\
Gemini 3.1 Pro   & .841* & .809* & .523* & .719* \\
Gemini 3.6 Flash & .805* & \textbf{.887}* & \textbf{.690}* & \textbf{.887}* \\
\addlinespace
Qwen3.5-27B      & .414  & .386  & .552* & .477 \\
Qwen3.5-35B-A3B  & .523* & .494* & .659* & .584* \\
Gemma-4-31B      & .442  & .460  & .395  & .552* \\
Kimi-VL-A3B      & .159  & .270  & .250  & .360 \\
MiMo-VL-7B       & $-$.070 & $-$.092 & .070 & .000 \\
\midrule
\makecell[l]{Human rater\\(leave-one-out)} & .643 [.614, .680] & .681 [.262, .866] & .496 [.442, .644] & .644 [.189, .894] \\
\bottomrule
\multicolumn{5}{@{}l@{}}{\footnotesize *~$p < 0.05$ ($n = 10$ videos). A significant $\tau_b$ indicates that the model's ranking agrees with the human consensus beyond chance.} \\
\end{tabular}
\end{table*}

All five proprietary VLMs were significantly associated with the consensus ranking of every human group. Against the combined human consensus, Gemini 3.6 Flash showed the strongest agreement ($\tau_b=.887$), followed by GPT-5.6 (.796), Gemini 3.1 Pro (.719), GPT-5 mini (.689), and Claude Opus 5 (.659). All five matched or exceeded the mean leave-one-out agreement of an individual human rater with the remaining raters (.644). The proprietary models also showed stronger agreement with the two blind-rater consensus rankings than with the accessibility-expert consensus.

Agreement was weaker and less consistent among the open-weight models. Only Qwen3.5-35B-A3B was significantly associated with every human-group consensus. Qwen3.5-27B and Gemma-4-31B showed significant agreement with some groups, whereas Kimi-VL-A3B and MiMo-VL-7B showed no significant association with any of the four consensus rankings.

As a human baseline, we also calculated leave-one-out agreement within each group by comparing each human rater with a consensus ranking constructed from the remaining raters. The bottom row of Table~\ref{tab:tau-consensus} reports the mean and range of these correlations. Comparing each VLM directly with individual human raters rather than with group consensus rankings yielded a similar pattern (Appendix~\ref{app:tau-consensus}), with the strongest proprietary models reaching levels of agreement comparable to or higher than mean human--human agreement, while the open-weight models generally showed weaker alignment.

\subsection{Examples of Human--VLM Agreement and Disagreement}
\label{sec:human-vlm-examples}

Human-rater notes and model rationales illustrate where overlapping flags reflected shared concerns, where category assignments differed, and what each identified independently.

\paragraph{Shared concerns and categories.}
In \textit{Spider-Man} (100--105\,s), the AD states, \textit{``Layered with luggages, Peter followed her in.''} Six of the seven human raters and eight of the nine models that flagged this window assigned Mismatched Tone. Their explanations also converged on the same wording problems: C8, a blind QC consultant, noted \textit{``using past tense and the wrong form of luggage,''} while Claude Opus 5 identified the incorrect plural, the awkward phrasing \textit{``layered with,''} and the break from the present-tense style. Here, agreement extended beyond the window and category to the specific concerns raised.

\paragraph{Different categories within shared windows.}
In \textit{Our Sun} (80--85\,s), the AD reads the on-screen text \textit{``8 minutes''} just after the narrator says it. Twelve of the 16 human raters who flagged this window assigned Over-described, while all nine models that flagged it assigned Timing Conflict. Their explanations nevertheless concerned the same repeated information. C23, a sighted accessibility expert wrote, \textit{``no need to say 8 minutes as the VO says it,''} while GPT-5.6 described an unnecessary pause used \textit{``solely to repeat the just-spoken phrase.''} GPT-5.6 assigned both categories, reflecting the connection between repetition and interruption in this example.

\paragraph{Concerns raised only by human raters.}
In \textit{Tangled} (35--40\,s), ten human raters flagged a passage referring to \textit{``a blond character''} and \textit{``a person on the floor,''} while no model flagged the window. Raters wanted character names and continuity with earlier action. C6, a blind QC specialist explained, \textit{``Names should be used here for context, not a blond character. She's leaning over the man she hit with the frying pan earlier but context is lost.''}

Later in the same video, across 100--110\,s, eight human raters flagged the absence of AD as Under-described, while no model flagged the sequence. C16, a sighted accessibility expert noted that the AD missed \textit{``describing the visual humor all the way to the end,''} and C22, a blind audience consultant asked, \textit{``What is happening?''} Unlike the earlier example, these concerns addressed visual action left undescribed rather than a problem with the wording of an existing description.

\paragraph{Concerns raised only by models.}
In \textit{Origami Fish} (30--35\,s), seven models, but no human raters, flagged the instruction, \textit{``Turn the paper 45 degree so the crease from the rectangle is vertical.''} Five models assigned Not Factual, correctly noting that making a horizontal crease vertical requires a 90-degree rather than a 45-degree rotation. By contrast, models also identified a smaller discrepancy in \textit{Matcha Latte}: the AD reads \textit{``An Onakasuit production,''} while the on-screen text reads \textit{``An Onakasuit\textbf{a} production.''} No human rater, including the four sighted accessibility consultants, flagged either discrepancy. 

Model-only flags could also reflect incorrect objections to the AD. In \textit{Ratatouille} (65--70\,s), the trained-describer AD states, \textit{``Skinner tries it. He clutches the tablecloth, smiling ... then stifles it.''} Eight models flagged this window, while no human rater did. Six models disputed the smile; Gemini 3.1 Pro described the AD as \textit{``completely misrepresenting his visibly unhappy and defeated reaction.''} Skinner does briefly smile before suppressing the expression, however, consistent with the description. This example shows that multiple models can share the same failure mode, particularly for brief and subtle visual events.

\FloatBarrier

%% file: sections/new-discussion.tex
\section{Discussion}
\label{sec:discussion}

\subsection{Evidence for RateAD as an AD Review Instrument}
\label{sec:discussion-instrument}

The evaluation provides three complementary forms of evidence for RateAD. First, raters produced consistent relative rankings of the ten videos despite substantial differences in how frequently individuals reported problems. The overall concordance ($W=.662$), as well as the values within each rater group ($W=.642$--$.797$), fall within the range commonly characterized as substantial agreement~\cite{landis1977measurement}. This suggests that RateAD captured a shared signal about which AD tracks raised relatively more or fewer concerns without requiring raters to flag at the same frequency.

Second, videos receiving more flags also tended to receive lower comprehension and enjoyment ratings. This relationship indicates that the problems recorded through RateAD were meaningfully associated with participants' broader judgments of the viewing experience. Examining relationships among measures in this way has also been emphasized as an important part of measurement validation in HCI~\cite{hornbaek2006current}. Third, the quality ordering placed the trained-describer and human-revised AD near the top and most minimal-prompt AI tracks near the bottom, consistent with the expected differences represented in the evaluation set.

Together, these findings support interpreting RateAD as an instrument for characterizing reported AD problems and relative quality under the studied review conditions. They do not establish that raters identified the same specific problems or that production source caused the observed differences.

RateAD's contribution lies in connecting these comparisons to the reports behind them. Overall ratings capture a viewer's assessment of the description, while timestamps, categories, and notes show where concerns occurred and what viewers found missing, unnecessary, inaccurate, or disruptive. Flag counts make it possible to compare descriptions, while the underlying reports help explain the differences between them.

\subsection{Structured Flags Capture Different Aspects of AD Quality}
\label{sec:discussion-human-differences}

Flag counts should not be interpreted as interchangeable units of error. The structured flags help show not only how many concerns reviewers reported, but also what kinds of problems they encountered. Although the three rater groups generally agreed on the relative quality of the videos, they differed in how they characterized those problems.

Blind audience raters assigned Timing conflict more often than the other groups: it accounted for 47.3\% of their AD-quality labels, compared with 21.1\% among QC specialists and 7.8\% among sighted accessibility experts. Their notes often pointed to descriptions that overlapped with dialogue, interrupted important source audio, or were poorly placed relative to events in the scene. QC specialists more often focused on tone and wording: Mismatched Tone accounted for 25.6\% of their labels, compared with 5.9\% among blind audience raters. Sighted accessibility experts, in contrast, assigned Not Factual more often (12.6\%, compared with 3.5\% among QC specialists and 1.8\% among audience raters), often questioning terms such as \textit{``surprised,'' ``curious,''} and \textit{``friendly''} because they viewed them as subjective characterizations.

The same concern could also be characterized in different ways. In \textit{Our Sun}, an extended description repeated information from the video's narration. Some raters emphasized the unnecessary content and selected Over-described, while others emphasized the interruption and selected Timing conflict. In \textit{Tangled}, the phrase \textit{``the purple-dressed character''} was labeled Mismatched Tone by some raters, Under-described by others, and in some cases both. These examples show that reviewers can identify the same problematic moment while emphasizing different aspects of what needs improvement.

These differences do not establish one perspective as correct. Prior reception research has, for example, found that more subjective and emotive AD can increase presence for blind and low vision audiences~\cite{walczak2017creative}. Rather, the results show that reviewers brought different experiences and evaluative priorities to the same material. The shared categories make these differences visible without making reviewers interchangeable or collapsing their judgments into a single overall score.

\subsection{Evaluating VLMs Through Structured Flags}
\label{sec:vlm-discussion}

Several VLMs produced video rankings that aligned with human consensus to a degree comparable to individual human raters and distinguished broad differences among the evaluated AD sources. This suggests that VLMs can provide a coarse view of relative AD quality across a collection, helping identify videos or sources that may require greater attention. Such rankings are useful for screening, but they do not indicate which descriptions should be revised or how consequential the underlying problems are.

RateAD makes this aggregate signal more useful by retaining each VLM judgment as a timestamped flag with a category and rationale. A reviewer can move from the ranking to the specific moment and assess whether the concern warrants revision. The contrast between \textit{Origami Fish} and \textit{Matcha Latte} illustrates this value: models identified a potentially consequential inaccurate instruction in the former, but only a minor discrepancy in the latter. Although both model-only findings identified factual differences, their relevance differed: the rotation error could interfere with following the folding instructions, whereas the missing letter in the credits had little consequence for following the recipe video.

Model agreement also requires interpretation. In Ratatouille, several VLMs raised the same incorrect objection. Because all models received the same 2-fps frame sample rather than continuous video, they could miss the same brief visual event. More broadly, VLMs may not have access to aspects of the viewing experience that human viewers do, particularly when judgments depend on brief events, subtle reactions, or timing. Convergence across models therefore does not by itself establish that a flagged passage contains an error.

VLM flags are therefore most useful as candidate concerns for human review rather than automatically verified errors. Aggregate results can narrow attention, while the timestamped flags preserve the evidence needed to inspect and act on individual judgments. VLMs need not reproduce every human flag to contribute to review; their value lies in helping prioritize attention while keeping human judgment central. This use of automated evaluation as evidence for human inspection rather than as a substitute for human judgment also reflects broader concerns about evaluating automated judges in relation to the decisions they are intended to support~\cite{shankar2024who}.

\subsection{Design Implications for Integrating RateAD into AD Platforms}
\label{sec:discussion-viewing}

Several consultants saw value in RateAD beyond the study itself. C18, a blind audience reviewer, wrote, \textit{``I love this menu and would love to see it as an alternate option for Youtube viewers with visual impairments.''} Other blind audience consultants similarly described the interaction as \textit{``fairly streamlined''} (C12), said \textit{``I appreciated the design''} (C4), and characterized it as \textit{``easy to flag and rate''} (C2). These comments suggest that structured flagging could extend beyond a dedicated evaluation task and serve as an optional way for viewers to report AD problems on platforms such as YouDescribe or streaming services~\cite{netflixADStyle, amazonADQC, disneyplusAD, FCCAudioDescription}. Rather than asking users to conduct a complete quality check, RateAD could connect everyday viewing with assessment by allowing them to flag specific descriptions that need review. This extends prior work on connecting user-reported accessibility problems to subsequent improvements~\cite{takagi2008social}.

RateAD also suggests a complementary human-in-the-loop approach to AD evaluation. As discussed in Section~\ref{sec:vlm-discussion}, VLMs can provide a coarse first pass and identify candidate concerns at particular moments. We do not treat these flags as verified errors. They could instead be shown to viewers or reviewers who indicate whether they agree, disagree, or interpret the description differently. This shifts part of the task from discovering possible problems to assessing proposed ones, while keeping human judgment over whether a flag is valid and how the description should be revised.

These two uses are complementary: viewers could raise concerns themselves during ordinary viewing, while VLM-generated flags could provide additional candidates for human review. Feedback collected voluntarily, however, could not be interpreted in the same way as the controlled ratings in this study. Viewers may watch different portions of a video and differ in whether they choose to report concerns, so an absence of flags would not indicate satisfactory AD. Future work should deploy RateAD in a longitudinal, in-the-wild study, examining how viewers use it outside a structured evaluation task.

%% file: appendix/app.tex
\appendix

\section{RateAD Consultants Instructions}
\label{app:instructions}

The following reproduces the full text of the in-app instructions shown to consultants. The guide is shown automatically on a reviewer's first sign-in and remains available from the \textbf{Instructions} link in the application header.

\subsection*{How RateAD works}

This guide explains the two main screens in RateAD: your rating queue and the screen where you review each video. The same header appears at the top of both screens.

\subsection*{The header}

Every page has the same header bar across the top. From left to right, it includes:

\begin{itemize}
  \item \textbf{RateAD}: On the queue page, this is the page title. On other pages, it also works as a back link to return to your queue.
  \item \textbf{Instructions}: Opens this guide.
  \item \textbf{Sign out}: Signs you out of RateAD.
\end{itemize}

\subsection*{Screen 1: Your rating queue}

After you sign in, you will land on your rating queue. Going down the page, you will find:

\begin{itemize}
  \item A \textbf{Practice Video} section with a \textbf{Start Practice} button. It's optional but highly recommended so you can familiarize yourself with the interface before your real ratings begin. If you prefer, you may skip it and go directly to the rating queue.
  \item A \textbf{Videos Rated} counter, such as ``3 of 10 rated.''
  \item A \textbf{Continue} button that opens the next item you have not finished.
  \item An \textbf{All items} list. Each row shows the video title, status, and an action button.
\end{itemize}

If an item is unfinished, its button says \textbf{Rate}. If you have already completed it, the button says \textbf{Review}, and the item shows a check mark.

To begin, select \textbf{Continue} to open the next unfinished item. Please rate items in the order they're shown. Keep track of the total time it takes you to complete all 10 videos. You'll be asked for this at the end.

At the bottom of this page, below the item list, is a card headed \textbf{A few final questions} with a \textbf{Take the survey} button. It takes you to a short set of closing questions about your experience, and is the last step in the study.

\noindent\textbf{IMPORTANT:} Only select the survey button after you've finished rating all items in your queue.

\subsection*{Screen 2: Rating an item}

When you open an item, the page starts with a heading that includes the item number and video title. From that heading, the controls appear in this order:

\begin{enumerate}
  \item \textbf{Video title}: The heading for the item you are rating.
  \item \textbf{YouTube player}: The next stop moves into the embedded YouTube player. You will land on YouTube's own Play/Pause button.
  \item \textbf{Hide YouTube controls}: Select this button to hide YouTube's built-in controls. This helps you avoid moving through every YouTube control, such as the share button, other thumbnails, and related video links, just to get past the player.
  \item A \textbf{video timeline slider} directly below the video, which you can use to skip back or ahead in the video. Pressing \texttt{T} from anywhere outside the YouTube player jumps straight to it.
  \item \textbf{Audio ducking sliders}: Two volume sliders, labeled \textbf{Description volume} and \textbf{Video volume}. The audio description plays as a separate track alongside the video's original audio, and each slider controls the volume of one of those sources. Adjust them independently to find a balance where the description is easy to hear over the video. You can also adjust them from anywhere on the page: hold \texttt{D} (description) or \texttt{V} (video) and press an arrow key.
  \item A custom \textbf{Play/Pause} button that will play and pause the video. It can also be activated using the \texttt{Space} bar.
  \item A \textbf{Flag a problem} button that will pause the video and open the issues menu. It can also be activated using the \texttt{F} key.
  \item A \textbf{Logged so far} list.
  \item A \textbf{Finish item} button at the bottom of the page.
\end{enumerate}

\noindent\textbf{NOTE:} Keyboard shortcuts such as \texttt{Space}, \texttt{F}, \texttt{T}, and \texttt{V} and \texttt{D} with arrow keys only work after focus has left the YouTube player. If the shortcuts do not respond, press \texttt{Tab} until you leave the player (the Hide YouTube controls button helps you get past it faster). The next tab after Hide YouTube controls should land you on the timeline slider. Once you are on the timeline, you are outside the YouTube player and all shortcuts work.

\subsubsection*{Video timeline slider}

Colored marks along the slider bar show where audio descriptions occur, yellow for \textbf{inline} descriptions and purple for \textbf{extended} descriptions, and a red playhead marks the current time.

Press \texttt{T} to jump to the slider (or select the bar), then move the playhead with the mouse or the keyboard: press \texttt{$\leftarrow$} or \texttt{$\rightarrow$} to skip 5 seconds, or \texttt{$\downarrow$} / \texttt{$\uparrow$} to nudge 1 second at a time. Seeking keeps your play state: if the video was paused it stays paused, and if it was playing it keeps playing.

\subsubsection*{Flagging a problem}

Select this button or press \texttt{F} to pause the video and open the issue menu. A single moment can have more than one issue, so select all that apply. The menu includes seven issue types:

\begin{enumerate}
  \item \textbf{Over-described}: The description says more than the moment needs. It may be too wordy, explain something obvious, or describe sounds or dialogue the audience can already hear.
  \item \textbf{Under-described}: The description leaves out information needed to follow what is happening, or there is a long stretch without description when one was needed.
  \item \textbf{Timing conflict}: The description overlaps dialogue or important audio, comes too early or too late, or uses inline description when extended description was needed, or vice versa.
  \item \textbf{Not factual}: The description names the wrong object, action, or person; describes something that is not there; or adds too much editorializing.
  \item \textbf{Mismatched tone}: The tone or vocabulary does not match the content, or feels inappropriate for the scene.
  \item \textbf{Technical issues}: Technical errors, such as Text-to-Speech glitches, audio drops, or rendering issues.
  \item \textbf{Other}: A problem not covered by the options above. Describe it in the Note field, which is required for this option.
\end{enumerate}

To log an issue, press its number key, \texttt{1} through \texttt{7}, or move to the issue and press \texttt{J}. Press the same key again to remove that issue. You must select at least one issue before saving; if nothing is wrong, press \texttt{Escape} to close the menu instead.

The \textbf{Note} field is optional, unless you selected \textbf{Other}, in which case it is required. Use this space to explain why you selected the issue(s) you did. You can type your note, or use dictation by pressing \texttt{Alt}+\texttt{S} on Windows or \texttt{Option}+\texttt{S} on Mac. While the flag menu is open, you can also press this shortcut from anywhere to start dictation, then press it again to stop.

\noindent\textbf{NOTE:} The first time you use dictation, your browser might ask for permission to use your microphone. Select \textbf{Allow while visiting the site} so dictation works for the rest of your session.

When you are done, press \texttt{Enter} to save and the video will resume automatically. To pause the video, use the Play/Pause button or press \texttt{Space}. Press \texttt{Escape} to close the menu.

\subsubsection*{Logged so far list}

This list shows every timestamp where you have flagged an issue. Each item includes the timestamp, the issue types selected for that moment, and \textbf{Edit} and \textbf{Remove} buttons.

Select the timestamp to jump back to that point in the video. Use \textbf{Edit} to reopen a flag and change its issues or note---the flag menu opens with your previous choices filled in, your changes replace the original, and the timestamp stays the same. Use \textbf{Remove} to delete any flag you do not want to keep.

Before finishing an item, review this list and make changes if needed. Then continue to the Finish Item button.

\subsubsection*{Finish item}

This button opens two final questions: one about how well you could follow the video, and one about how much you enjoyed it. Each question has five choices, where 1 is the lowest/worst and 5 is the highest/best.

Choose a rating by pressing \texttt{1} through \texttt{5}, or by using the \texttt{$\leftarrow$} and \texttt{$\rightarrow$} arrow keys.

Below the two questions there is a \textbf{note} field where you can add any other thoughts about the video or its description. This is optional; you can leave it blank. You can type into it, or use dictation the same way as the flag note by pressing \texttt{Alt}+\texttt{S} on Windows or \texttt{Option}+\texttt{S} on Mac.

Once both questions are answered, press \texttt{Enter} to submit and finish the item. Press \texttt{Escape} to exit without submitting.

After you submit, you will automatically return to your queue.

\subsection*{Keyboard shortcuts}

\textbf{Important Note on Focus:} Keyboard shortcuts (including \texttt{Space}, \texttt{F}, \texttt{T}, \texttt{V} and \texttt{D} with arrow keys) don't work while your focus is inside the YouTube player. If they aren't responding, use \texttt{Tab} until you leave the player (the Hide YouTube controls button helps you get past it faster). The next tab after Hide YouTube controls should land you on the timeline slider. Once you are on the timeline, you are outside the YouTube player and all shortcuts work.

\subsubsection*{Video Playback \& Main Rating Screen}

\paragraph{Video Timeline Slider}
Press \texttt{T} anywhere on the page to jump straight to the timeline slider below the video, then use these keys to skip ahead or rewind. Seeking keeps your play state: paused stays paused, playing keeps playing.

\begin{table}[h]
  \centering
  \begin{tabular}{ll}
    \toprule
    \textbf{Shortcut} & \textbf{Action} \\
    \midrule
    \texttt{$\leftarrow$} / \texttt{$\rightarrow$} & Skip backward / forward 5 seconds \\
    \texttt{$\downarrow$} / \texttt{$\uparrow$} & Nudge backward / forward 1 second (fine control) \\
    \bottomrule
  \end{tabular}
\end{table}

\paragraph{Volume shortcuts (work anywhere on the page)}
Hold the letter, then press an arrow key. You do not need to move focus to a slider first. Left and Right are the regular step; Up and Down are the fine step. Keeping the arrow held sweeps the volume smoothly.

\begin{table}[h]
  \centering
  \begin{tabular}{ll}
    \toprule
    \textbf{Shortcut} & \textbf{Action} \\
    \midrule
    \texttt{V}+\texttt{$\leftarrow$} / \texttt{V}+\texttt{$\rightarrow$} & Video volume down / up by 5 \\
    \texttt{V}+\texttt{$\downarrow$} / \texttt{V}+\texttt{$\uparrow$} & Video volume down / up by 1 (fine control) \\
    \texttt{D}+\texttt{$\leftarrow$} / \texttt{D}+\texttt{$\rightarrow$} & Description volume down / up by 5 \\
    \texttt{D}+\texttt{$\downarrow$} / \texttt{D}+\texttt{$\uparrow$} & Description volume down / up by 1 (fine control) \\
    \bottomrule
  \end{tabular}
\end{table}

\paragraph{Play, Pause \& Flagging}

\begin{table}[h]
  \centering
  \begin{tabular}{ll}
    \toprule
    \textbf{Shortcut} & \textbf{Action} \\
    \midrule
    \texttt{Space} bar & Play / Pause the video \\
    \texttt{F} & Pause video and open the \textbf{Flag a Problem} menu \\
    \bottomrule
  \end{tabular}
\end{table}

\subsubsection*{Flagging a Problem Menu}

When the issue menu is open, you can use these shortcuts to log problems and notes quickly:

\paragraph{1. Selecting Issue Types}
Pressing the number toggles the issue on. Pressing it a second time removes it.

\begin{itemize}
  \item \texttt{1}: \textbf{Over-described} (Too wordy, obvious, or repeating audible sounds/dialogue)
  \item \texttt{2}: \textbf{Under-described} (Missing critical info, or too long without a description)
  \item \texttt{3}: \textbf{Timing conflict} (Overlaps dialogue, too early/late, or wrong description type)
  \item \texttt{4}: \textbf{Not factual} (Wrong object/action/person, describing things not there, editorializing)
  \item \texttt{5}: \textbf{Mismatched tone} (Inappropriate vocabulary or tone for the scene)
  \item \texttt{6}: \textbf{Technical issues} (Text-to-Speech glitches, audio drops, or rendering issues)
  \item \texttt{7}: \textbf{Other} (A problem not listed above; requires a note describing it)
  \item \texttt{J}: Toggle the currently highlighted/focused issue on or off
\end{itemize}

\paragraph{2. Dictation \& Menu Controls}

\begin{table}[h]
  \centering
  \begin{tabular}{p{0.32\linewidth}p{0.6\linewidth}}
    \toprule
    \textbf{Shortcut} & \textbf{Action} \\
    \midrule
    \texttt{Alt}+\texttt{S} (Windows) / \texttt{Option}+\texttt{S} (Mac) & Start / Stop Dictation (works anywhere while the menu is open to fill out the optional Note field) \\
    \texttt{Enter} & Save \& Resume (saves your flags/notes and automatically unpauses the video; requires at least one selected issue, and a note if Other is selected) \\
    \texttt{Escape} & Close the flag menu \\
    \bottomrule
  \end{tabular}
\end{table}

\subsubsection*{Finish Item Screen}

Once you select \textbf{Finish Item} at the bottom of the page, use these keys to answer the final two wrap-up questions:

\begin{table}[h]
  \centering
  \begin{tabular}{p{0.32\linewidth}p{0.6\linewidth}}
    \toprule
    \textbf{Shortcut} & \textbf{Action} \\
    \midrule
    \texttt{1} through \texttt{5} & Select your score choice (higher numbers = better experience) \\
    \texttt{$\leftarrow$} / \texttt{$\rightarrow$} (Arrow Keys) & Move between the rating choices \\
    \texttt{Enter} & Submit (only works after answering both questions; returns you to the queue) \\
    \texttt{Escape} & Exit the final questions screen \\
    \bottomrule
  \end{tabular}
\end{table}

\section{RateAD Rating Queue}
\label{app:queue}

\begin{figure}[h]
  \centering
  \includegraphics[width=0.7\linewidth]{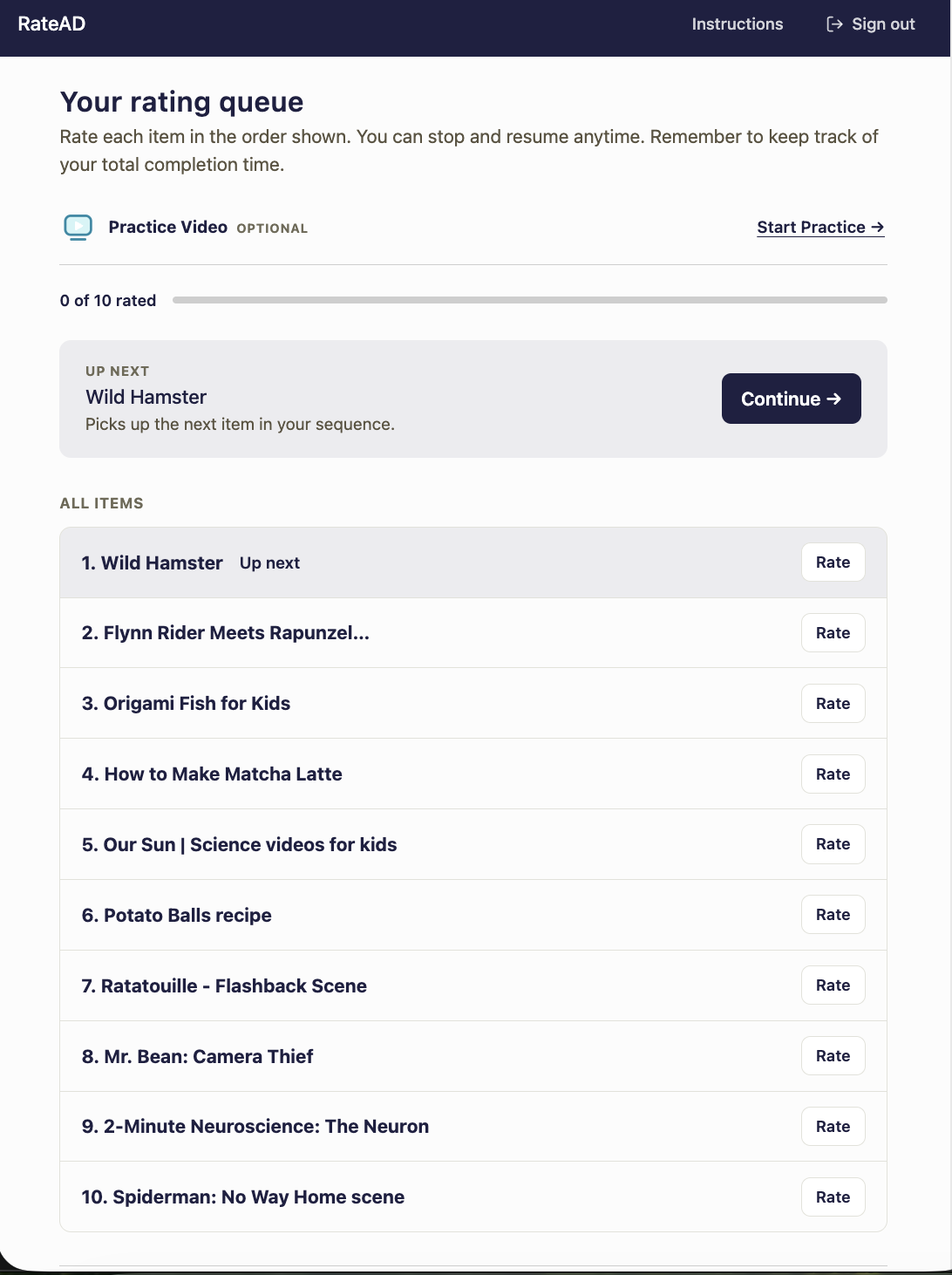}
  \caption{The RateAD rating queue. From top to bottom: the page heading and instructions, an optional practice video, a progress counter (``0 of 10 rated''), an \textit{Up next} card with a \textit{Continue} button, and the full list of ten assigned videos, each with a \textit{Rate} button.}
  \Description{Screenshot of a web page titled ``Your rating queue'' with a dark navy header bar reading RateAD, Instructions, and Sign out. Below the title, a sentence asks the participant to rate items in order, notes they can stop and resume anytime, and reminds them to track total completion time. A ``Practice Video'' row marked OPTIONAL has a ``Start Practice'' link on the right. A progress bar reads ``0 of 10 rated.'' A gray card labeled UP NEXT shows ``Wild Hamster'' with the note ``Picks up the next item in your sequence'' and a navy ``Continue'' button. Under the heading ALL ITEMS is a numbered list of ten videos, each with a ``Rate'' button: Wild Hamster (marked Up next), Flynn Rider Meets Rapunzel, Origami Fish for Kids, How to Make Matcha Latte, Our Sun | Science videos for kids, Potato Balls recipe, Ratatouille - Flashback Scene, Mr. Bean: Camera Thief, 2-Minute Neuroscience: The Neuron, and Spiderman: No Way Home scene.}
  \label{fig:queue}
\end{figure}

Figure~\ref{fig:queue} shows the rating queue screen participants land on after signing in.

% Appendix C: full VLM evaluation prompt.
% Requires \usepackage{listings} in the preamble.

\section{VLM Evaluation Prompt}
\label{app:prompt}

The VLM rater receives a fixed system prompt (Listing~\ref{lst:system}) and, for each segment, a user message assembled from the template in Listing~\ref{lst:user}. The user message contains the full AD track and dialogue transcript for the video as JSON, a chronological timeline of the current segment, and the segment's timestamped frames. Placeholders in braces are filled per segment.

\begin{lstlisting}[style=prompt,caption={System prompt.},label={lst:system}]
You are a professional audio description (AD) quality-control reviewer with experience evaluating description tracks for blind and low-vision viewers.

## AD QUALITY PRINCIPLES

Evaluate the AD as a professional describer would:

* Describe what is visually important, clearly and concisely.
* Be factual; avoid unsupported interpretation or editorializing.
* Do not repeat information already clear from dialogue or already adequately established in the AD.
* Consider descriptions in context rather than evaluating every line in isolation.
* Read important on-screen text accurately.
* Use appropriate names and terminology when known.
* Prefer active, direct phrasing for visible actions when natural.
* Use complete, grammatical phrasing appropriate to the available time.
* Do not give away surprises, reveals, or sight gags before they happen.
* Match the mood and style of the video.
* Use INLINE when possible and EXTENDED when necessary.
* Avoid unnecessary pauses that disrupt the flow of the video.
* Do not expect every visible detail to be described.
* Describe color only when it is important or meaningful in context.
* Do not censor relevant visual information.

**Less is often better when the necessary visual information is still conveyed clearly.**

Your task is to identify **specific problems in the AD** using professional description principles. Evaluate whether the description is accurate, appropriately detailed, well timed, clearly written, and suitable for the video.

The frames are samples of the surrounding action. Do not expect a description to match exactly what is visible at its start_time; judge it against the nearby sequence of frames and the visual event it describes.

## WHAT YOU RECEIVE

You receive:

1. The complete dialogue and AD data for the full video as structured JSON, for context.
2. Video frames for the current segment being evaluated, each labelled with its timestamp.

Dialogue entries include fields such as `dialog_text`, `dialog_start_time`, and `dialog_end_time`.

AD entries include `index`, `description_text`, `description_type`, `playback_type`, `start_time`, `duration`, and `end_time`.

Use the full dialogue and AD track for context, but **evaluate and flag only problems that occur in the current segment**.

## WHAT TO FLAG

* For a flawed existing description, flag the issue at its `start_time`.
* If important visual information is completely missing, flag `under_described` at the approximate point where the missing description should have begun.
* A moment may have multiple issue types when distinct problems are present.
* Only use the categories below.

### `over_described`

The AD says more than the moment needs.

Examples:

* unnecessary or excessive visual detail,
* repeating information already clear from dialogue,
* repeating information already described by another AD clip,
* wording that is unnecessarily wordy or elaborate.

### `under_described`

The AD leaves out visual information that should reasonably be described.

Examples:

* an important action, person, object, or visual change is missing,
* important spatial or contextual information is omitted,
* relevant on-screen text is missing,
* a visually important moment that needs description has none,
* a description mentions an event but omits an important visual detail needed to understand what happened.

### `timing_conflict`

The AD is poorly placed relative to the visual content or interferes with the original dialogue.

Examples:

* a description occurs noticeably too early or too late for the action it describes,
* INLINE AD overlaps dialogue or does not fit naturally in the available gap
* INLINE AD contains necessary visual information that cannot reasonably fit in the available gap and should have been extended.
* EXTENDED AD is used unnecessarily.
* EXTENDED AD is needed to deliver important information clearly but INLINE is used instead.

For INLINE AD, use `start_time` and `end_time` to judge placement. For EXTENDED AD, judge timing by `start_time` only because the video pauses while the description plays.

Treat visual events occurring within approximately ±8 seconds of the description as acceptably timed. An action occurring shortly after a description is normal anticipatory placement, not a timing problem by itself.

Before flagging a description as too early or too late, check every attached frame from its start_time through its end. Flag only if the described action never appears anywhere in that span, and cite in your evidence the frame timestamps that establish when the action actually occurs.

### `not_factual`

The AD inaccurately describes what is shown or adds unsupported interpretation.

Examples:

* the wrong person, object, action, location, direction, color, quantity, or other visual detail,
* something is described that is not present,
* an action or event is misstated,
* a spatial relationship is incorrect,
* thoughts, motives, emotions, or interpretations are asserted without sufficient visual support.

Judge the description against the surrounding visual event, not only the exact frame at its start_time. If the described action occurs shortly before or after the description, it is not a factual error merely because a different action is visible at that exact timestamp. Before flagging, check every attached frame within ±8 seconds of the description; flag only if no frame in that span supports the description, and cite the frame timestamps you checked in your evidence.

### `mismatched_tone`

The wording, vocabulary, grammar, or style is noticeably unsuitable for clear professional AD or does not fit the content or mood of the video.

Examples:

* language that clashes with the scene, genre, audience, or mood,
* unnecessarily technical or difficult vocabulary,
* awkward or unclear phrasing,
* grammatical errors,
* inconsistent or inappropriate tense,
* sentence fragments when a natural complete sentence would be more appropriate,
* unnecessarily passive wording when active phrasing would describe the action more clearly.

A segment may have no problems. Flag issues that represent meaningful departures from good AD practice.

## OUTPUT

For each issue, provide:

* **timestamp**
* **issue category**
* **clip_index**: the `index` of the AD entry the issue concerns, or `null` when the issue is that no description exists at that moment
* **evidence**: relevant AD text, visual evidence, or dialogue
* **rationale**: a concise explanation of the problem

If there are no meaningful problems in the current segment, return **no flags**.
\end{lstlisting}

\begin{lstlisting}[style=prompt,caption={Per-segment user message template. \texttt{\{video\_context\}} is the full AD track and dialogue as JSON (fields: \texttt{index}, \texttt{start\_time}, \texttt{end\_time}, \texttt{duration}, \texttt{playback\_type}, \texttt{description\_type}, \texttt{description\_text}; \texttt{dialog\_start\_time}, \texttt{dialog\_end\_time}, \texttt{dialog\_text}). \texttt{\{timeline\}} lists the segment's dialogue lines, AD clips (marked INLINE or EXTENDED, with a note on where an extended pause falls within a dialogue line), and any undescribed stretch of 3\,s or longer, in chronological order.},label={lst:user}]
FULL VIDEO DATA (all AD and dialogue, for context):

{video_context}

=== CURRENT SEGMENT: {seg_start}s - {seg_end}s ===

What the viewer experiences in this segment:

{timeline}

Surrounding context:
  previous description before this segment: {prev}   e.g. "#3 at 41.2s (runs to 44.0s)" or "none — this is the start of the video"
  next description after this segment: {next}        e.g. "#7 at 92.5s" or "none — no further descriptions in this video"

Attached are {num_frames} frames sampled evenly across {seg_start}s-{frame_end}s, in chronological order. Each frame is immediately preceded by its timestamp in the form [12.5s] — use those labels to judge when something happens on screen, rather than estimating from a frame's position in the sequence.

The frames run past the end of this segment on purpose: a description is normally delivered just before the action it describes, so the evidence for a description near the end of the segment is in those later frames. Use them to check what a description refers to.

Report only problems occurring between {seg_start}s and {seg_end}s. Descriptions starting outside this range are context and are evaluated in their own segment.
\end{lstlisting}

\section{VLM vs. individual human rater}
\label{app:tau-consensus}

\begin{table}[H]
\centering
\renewcommand{\arraystretch}{1.2}
\setlength{\tabcolsep}{4pt}
\small
\caption{Pairwise Kendall's $\tau_b$ between each VLM and individual human raters across the ten videos. Cells show mean (median) [min, max]. The bottom row reports pairwise agreement among humans within each group.}
\Description{A table of pairwise Kendall's tau-b between each VLM and individual human raters, rather than against a group consensus. Rows list the ten models, grouped as five proprietary and five open-source, with a final row giving pairwise agreement among the humans themselves as a baseline. The four columns are the three human groups, labeled with their sizes, and all 23 humans combined. Each cell reports the mean, the median in parentheses, and the minimum and maximum in brackets, so the spread is visible alongside the average. The pattern matches the consensus-based table: proprietary models meet or exceed the human baseline, open-source models fall below it, and MiMo-VL-7B is negative throughout. The bracketed ranges are wide for every model, and several span zero.}
\label{tab:tau-pairwise}
\begin{tabular}{@{}l cccc@{}}
\toprule
Model & \makecell{Blind QC\\specialists ($n=4$)} & \makecell{Blind\\audiences ($n=15$)} & \makecell{Accessibility\\experts ($n=4$)} & \makecell{All\\humans ($n=23$)} \\
\midrule
Claude Opus 5    & .679 (.697) [.510, .810] & .581 (.635) [.193, .781] & .536 (.534) [.432, .643] & .590 (.635) [.193, .810] \\
GPT-5.6          & .735 (.725) [.706, .782] & .709 (.733) [.386, .976] & .478 (.443) [.341, .682] & .673 (.714) [.341, .976] \\
GPT-5 mini       & .537 (.507) [.368, .764] & .547 (.552) [.236, .835] & .435 (.382) [.333, .644] & .526 (.489) [.236, .835] \\
Gemini 3.1 Pro   & .712 (.712) [.672, .753] & .681 (.704) [.358, .942] & .455 (.461) [.270, .628] & .647 (.678) [.270, .942] \\
Gemini 3.6 Flash & .662 (.708) [.471, .762] & .685 (.738) [.145, .953] & .547 (.560) [.386, .682] & .657 (.686) [.145, .953] \\
\addlinespace
Qwen3.5-27B      & .353 (.349) [.165, .552] & .378 (.333) [.048, .708] & .404 (.371) [.259, .614] & .378 (.340) [.048, .708] \\
Qwen3.5-35B-A3B  & .433 (.384) [.302, .659] & .426 (.442) [.095, .700] & .445 (.445) [.306, .584] & .431 (.395) [.095, .700] \\
Gemma-4-31B      & .401 (.395) [.372, .442] & .472 (.443) [.293, .766] & .315 (.339) [.169, .414] & .432 (.414) [.169, .766] \\
Kimi-VL-A3B      & .183 (.217) [.047, .250] & .265 (.276) [$-$.025, .427] & .225 (.231) [.135, .302] & .244 (.235) [$-$.025, .427] \\
MiMo-VL-7B       & $-$.089 ($-$.117) [$-$.145, .023] & $-$.082 ($-$.120) [$-$.283, .220] & $-$.011 ($-$.038) [$-$.289, .322] & $-$.071 ($-$.119) [$-$.289, .322] \\
\midrule
Human--human & .599 (.606) & .588 (.624) & .396 (.328) & .538 (.562) \\
\bottomrule
\end{tabular}
\end{table}